\documentclass[preprintnumbers,floatfix,letterpaper,aps,prd,nofootinbib,onecolumn]{revtex4-2}
\usepackage{amsmath,amsfonts,latexsym,amssymb,graphicx,graphics,epsfig,color,makeidx,array}
\usepackage{xcolor,diagbox}
\usepackage{multirow}
\usepackage[colorlinks,linkcolor=blue,anchorcolor=blue,citecolor=blue,urlcolor=blue]{hyperref}
\usepackage{mathrsfs}
\usepackage{bm,dcolumn,epstopdf,epsf,mathbbol,slashed,mathcomp,simplewick}
\usepackage{makecell}

\begin{document}

\title{Gravitational waveforms from resonant bound orbits around a hairy Kerr black hole}

\author{Sen Yang${}^{a}$}
\email{yangs@lzit.edu.cn, Corresponding author}

\author{Yu-Peng Zhang${}^{b, c}$}
\email{zhangyupeng@lzu.edu.cn}

\author{Yu-Qiang Liu${}^{a}$}
\email{liuyq@lzit.edu.cn}

\author{Yu-Xiao Liu${}^{b, c}$}
\email{liuyx@lzu.edu.cn, Corresponding author}

\affiliation{
${}^{a}$ Department of Basic Courses, \\
Lanzhou Institute of Technology, Lanzhou 730050, China\\
${}^{b}$ Lanzhou Center for Theoretical Physics, \\
Key Laboratory of Theoretical Physics of Gansu Province,\\
Key Laboratory for Quantum Theory and Applications of MoE,\\
Gansu Provincial Research Center for Basic Disciplines of Quantum Physics\\
Lanzhou University, Lanzhou 730000, China\\
${}^{c}$ Institute of Theoretical Physics $\&$ Research Center of Gravitation,\\
School of Physical Science and Technology,\\Lanzhou University, Lanzhou 730000, China\\}
\date{\today}

\begin{abstract}

The bound geodesic motion of test particles and the associated orbital resonances provide sensitive probes of the spacetime geometry of rotating black holes. Gravitational waves emitted by extreme mass-ratio inspirals offer a complementary means of testing deviations from the Kerr paradigm. In this work, we investigate bound timelike geodesics, resonant orbits, and their gravitational-wave signatures in the spacetime of a hairy Kerr black hole. This stationary and axisymmetric solution is characterized by a dimensionless hair parameter $\alpha$ and a primary hair length scale $l_0$, and reduces to the Kerr solution in the limit $\alpha=0$. Since the hairy deformation enters only through the radial metric function $\Delta(r)$, the Hamilton--Jacobi equation remains separable, enabling the extension of the standard Kerr geodesic formalism to this spacetime. We parameterize generic eccentric and inclined orbits in terms of the orbital elements $(p,e,z_1)$ and determine the corresponding constants of motion $(E,L_z,Q)$ by solving the resulting algebraic equations. Based on the three fundamental orbital frequencies, we identify radial--polar and radial--azimuthal resonances and examine how the hairy parameters influence their locations. For selected equatorial resonant orbits, we further construct physically scaled numerical kludge waveforms to explore the imprints of orbital resonances on the emitted gravitational radiation. Our results demonstrate that the hairy deformation modestly shifts the locations of orbital resonances and alters the associated orbital dynamics, thereby leaving characteristic imprints on the gravitational-wave waveforms.

\end{abstract}


\maketitle

\section{Introduction}
\label{Introduction}

An extreme mass-ratio inspiral (EMRI) consists of a stellar-mass compact object gradually inspiraling into a supermassive black hole~\cite{AmaroSeoane:2018, AmaroSeoane:2023}. During its prolonged motion through the strong gravitational field of the central object, the compact body probes the underlying spacetime geometry, leaving characteristic imprints on the emitted gravitational waves. EMRIs therefore provide a particularly sensitive means of investigating strong-field gravity and testing the nature of astrophysical black holes~\cite{Barausse:2020rsu, Glampedakis:2005hs}. In general relativity, an isolated, stationary, and asymptotically flat black hole in vacuum is described by the Kerr metric, which is uniquely determined by its mass and spin under appropriate regularity assumptions~\cite{Kerr1963,Carter1971,Chandrasekhar1983}. Consequently, observable deviations from the Kerr geometry could indicate the presence of additional gravitational degrees of freedom or new physics beyond the standard Kerr description~\cite{Israel:1967,Hawking:1972,Robinson:1975,Chrusciel:2012}. Testing the Kerr hypothesis has thus become a major objective of strong-field astrophysics~\cite{Berti:2015}. The long duration of EMRI signals makes them particularly valuable for this purpose. A compact object can complete a large number of orbital cycles in the strong-field region before reaching the central black hole, allowing even small deviations from the Kerr geometry to accumulate into measurable phase differences in the gravitational-wave signal~\cite{Hughes2000,BarackCutler2004,Gair2013}. The emitted waves also encode information about the multipolar structure of the central object~\cite{Ryan1995Mapping,Ryan1997}. Future space-based detectors, including the Laser Interferometer Space Antenna (LISA)~\cite{LISA:2017pwj}, Taiji~\cite{Hu:2017mde}, and TianQin~\cite{TianQin:2015yph}, are expected to observe EMRIs in the millihertz frequency band, while the proposed DECIGO detector will provide complementary observations at higher frequencies~\cite{Musha:2017usi}. However, accurately modeling EMRI gravitational-wave signals remains challenging because of the extreme mass ratio and the large number of orbital cycles involved~\cite{Hughes:2000ssa}. Developing reliable waveform models is therefore essential for extracting the information carried by these signals.

The orbital dynamics of test particles in the Kerr spacetime provides the theoretical foundation for understanding EMRIs~\cite{Berti:2015}. Owing to the separability of the Hamilton--Jacobi equation, a bound timelike geodesic is characterized by three constants of motion: the specific energy $E$, the specific axial angular momentum $L_z$, and the Carter constant $Q$. The corresponding motion is governed by three fundamental frequencies, namely the radial frequency $\Omega_r$, the polar frequency $\Omega_\theta$, and the azimuthal frequency $\Omega_\phi$~\cite{Carter1968,Schmidt2002,Mino2003,FujitaHikida2009}. These frequencies determine the characteristic timescales of the orbital motion and provide a natural framework for identifying resonant configurations. When two fundamental frequencies satisfy a rational relation, the corresponding orbital degrees of freedom become commensurate, leading to periodic motion in the associated orbital coordinates. Such resonant trajectories provide a useful characterization of the strong-field orbital structure and offer a means of probing the underlying spacetime geometry. In particular, resonant and periodic orbits have been extensively investigated in relativistic dynamics and EMRI systems~\cite{LevinPerezGiz2008,Flanagan:2012kg,Hinderer:2008dm,Brink2015,Berry2016,SperiGair2021,Levati2025}. Periodic and zoom--whirl orbits are also characteristic features of strong-field gravitational dynamics and occur in both comparable-mass and extreme mass-ratio systems~\cite{Healy:2009}. It is worth distinguishing the frequency commensurabilities of bound geodesics considered here from transient resonances~\cite{Flanagan:2010cd} that can arise during the inspiral evolution of an EMRI. The former provide a way to characterize the orbital structure of a stationary background, whereas the latter concern the dynamical evolution of the inspiraling system.

The connection between orbital resonances and gravitational-wave emission is particularly important when investigating deviations from the Kerr geometry~\cite{Brink2015,Berry2016}. A deformation of the central object's spacetime can modify the radial, polar, and azimuthal frequencies, thereby shifting the locations at which resonant conditions are satisfied. These changes can alter the shapes and configurations of periodic trajectories and, in turn, affect the gravitational-wave waveforms generated by the orbiting compact object. Investigating this connection therefore provides a way to explore how deviations from the Kerr metric influence the orbital dynamics and gravitational-wave signatures of EMRIs. More generally, EMRIs have been widely employed to investigate alternative theories of gravity and black hole spacetimes beyond the Kerr family~\cite{Cardenas-Avendano:2024,CardosoPani:2019,Barack:2006pq}. Previous studies have explored EMRI dynamics and gravitational-wave signatures in Chern--Simons gravity~\cite{Canizares:2012}, parametrically deformed black hole metrics~\cite{Xin:2019}, and spacetimes endowed with additional fundamental fields~\cite{Maselli:2022,Zhang:2023,Zhang:2024,Zi:2025lio,Collodel:2022}. Further investigations have addressed the integrability and symmetry properties of non-Kerr spacetimes~\cite{Destounis:2020,Destounis:2023}, as well as EMRIs in Einstein--dilaton--Gauss--Bonnet gravity~\cite{Tan:2024}, quantum-gravity-inspired black hole metrics~\cite{Fu:2024,Zi:2024jla,Liu:2024qci,Yang:2024cnd,Yang:2025esa}, Kalb--Ramond field models~\cite{Xia:2025}, and Kerr--MOG spacetimes~\cite{Qiao:2024gfb}. Resonant and periodic orbits in modified-gravity black hole spacetimes have also attracted increasing attention as potential probes of deviations from the Kerr geometry~\cite{Tu:2023xab,Yang:2024lmj,Jiang:2024cpe,Dai:2026,Lin:2026}. For waveform modeling, the gravitational self-force provides a systematic perturbative framework for describing radiation reaction in EMRIs~\cite{Poisson:2011}. However, fully self-consistent self-force waveform calculations remain computationally demanding. Approximate waveform models, particularly analytic and numerical kludge schemes, therefore provide practical alternatives for investigating EMRI dynamics and gravitational-wave signatures~\cite{Sopuerta:2011te,Gair2005,Babak2007,Chua:2015,Chua:2017}. These approaches combine relativistic orbital dynamics with approximate gravitational-wave emission prescriptions, such as the flat-spacetime quadrupole formula~\cite{Peters:1963,Peters:1964}.

Among the possible non-Kerr backgrounds, black holes endowed with scalar, vector, or dilaton hair arise naturally in extensions of general relativity and string theory~\cite{Gibbons:1982,Gibbons:1988,Garfinkle:1991,Cardoso:2016,HerdeiroRadu2016}. Gravitational decoupling provides a systematic method for generating deformed black hole geometries from known seed solutions by introducing an additional conserved energy--momentum tensor~\cite{Ovalle2018,Contreras2021}. Applied to a spherically symmetric seed, this procedure yields a hairy Schwarzschild black hole characterized by a dimensionless hair parameter $\alpha$ and a primary-hair length scale $l_0$~\cite{Ovalle2018}. Its rotating counterpart, known as the hairy Kerr black hole, modifies the Kerr horizon function $\Delta(r)$ through an exponential correction proportional to $\alpha r^2 e^{-r/(M-l_0/2)}$ and reduces to the Kerr solution in the limit $\alpha=0$~\cite{Contreras2021}. This spacetime has been investigated in various astrophysical and gravitational contexts, including black hole shadows~\cite{Afrin2021}, strong gravitational lensing~\cite{Islam2021}, quasi-periodic oscillations~\cite{Liu2023}, thin accretion disks~\cite{Li2025}, orbital precession and Lense--Thirring effects~\cite{Wu2023}, superradiance and quasinormal modes~\cite{Li2023QNM}, energy extraction through magnetic reconnection~\cite{Li2023Energy}, thermodynamics~\cite{Mahapatra2022}, weak cosmic censorship~\cite{Zhao2024}, and the chaotic dynamics of spinning particles~\cite{Dalui2026}. Of particular relevance to the present work are studies of orbital motion and gravitational radiation in this spacetime. Ref.~\cite{Zi2023} calculated the energy fluxes of EMRIs on equatorial circular orbits within the adiabatic approximation. The bound geodesic motion and associated gravitational radiation were subsequently investigated in Ref.~\cite{Meng2024}, while the gravitational-wave signatures of spinning particles were studied in Ref.~\cite{Dalui2026GW}. Despite this progress, the effects of the hairy deformation on generic bound orbits and their resonant structures remain insufficiently understood. In particular, the combined effects of orbital eccentricity and inclination, the correspondence between orbital parameters and constants of motion, and the locations and properties of frequency resonances have not yet been systematically explored within a unified framework. Moreover, how the deformation-induced changes in resonant trajectories are reflected in the gravitational-wave waveforms remains to be clarified. These open questions motivate a systematic investigation of bound geodesics, orbital resonances, and their gravitational-wave signatures in the hairy Kerr spacetime.

In this work, we investigate bound timelike geodesics, resonant periodic orbits, and their gravitational-wave waveforms in the hairy Kerr spacetime. We first characterize generic eccentric and inclined orbits using the orbital parameters $(p,e,z_1)$, where $p$ is the semi-latus rectum, $e$ is the eccentricity, and $z_1=\cos\theta_{\rm min}$ specifies the polar turning point and hence the orbital inclination. Here, $z_1=0$ corresponds to an equatorial orbit, while $z_1\to1$ approaches the polar-orbit limit. The corresponding constants of motion $(E,L_z,Q)$ are determined from the geodesic turning-point conditions. We then calculate the three fundamental orbital frequencies and use their rational relations to identify resonant configurations. In particular, we investigate low-order radial--polar resonances for inclined orbits and radial--azimuthal resonances for equatorial eccentric orbits. By varying the hairy parameters, we examine how the resonance locations shift and how the corresponding periodic trajectories are modified. Finally, for representative equatorial resonant orbits, we construct gravitational-wave waveforms using the numerical kludge (NK) approach and investigate how the hairy parameters affect the orbital periods and the resulting time-domain waveforms. Through these analyses, we aim to clarify the effects of the hairy deformation on the orbital dynamics, resonant structure, and gravitational-wave signatures of EMRIs.

This paper is organized as follows. In Sec.~\ref{sec2}, we introduce the hairy Kerr spacetime and derive the equations governing timelike geodesic motion. We also discuss equatorial circular orbits and the innermost stable circular orbit (ISCO). In Sec.~\ref{sec3}, we investigate generic bound orbits and resonant periodic trajectories, focusing on the correspondence between orbital parameters and constants of motion and the effects of the hairy deformation on resonance locations and orbital configurations. In Sec.~\ref{sec4}, we construct gravitational-wave waveforms and examine the effects of the hairy parameters on their time-domain behavior. Finally, Sec.~\ref{sec5} presents our conclusions and discusses possible extensions of this work. Throughout this paper, we use geometrized units with $G=c=1$.

\section{The hairy Kerr black hole and the geodesic equations}
\label{sec2}
\renewcommand{\theequation}{2.\arabic{equation}}
\setcounter{equation}{0}

The hairy black hole solutions considered in this work are constructed through the gravitational decoupling method, in which an additional conserved gravitational source is introduced to deform a seed vacuum solution while satisfying the strong energy condition~\cite{Ovalle2018,Contreras2021}. Starting from the Schwarzschild solution, the corresponding static and spherically symmetric hairy black hole is described by the line element
\begin{eqnarray}\label{eq:seed}
	ds^2 = -f(r)\,dt^2 + \frac{dr^2}{f(r)}
	+r^2 d\theta^2+r^2\sin^2\theta\,d\phi^2 .
\end{eqnarray}
The metric function $f(r)$ takes the form
\begin{eqnarray}
	f(r) = 1-\frac{2M}{r}
	+\alpha\,e^{-r/(M-l_0/2)} ,
	\label{eq:lapse}
\end{eqnarray}
where $M$ is the black hole mass, $\alpha$ is a dimensionless parameter characterizing the deformation induced by the surrounding matter, and $l_0=\alpha l$ represents the primary hair, with $l$ being a length scale associated with the matter sector~\cite{Ovalle2018}. The condition $l_0<2M$ ensures that the exponential correction is well defined and decays at large radial distances, preserving the asymptotic flatness of the spacetime. In the limit $\alpha=0$, the additional matter contribution vanishes, and the Schwarzschild solution is recovered.

The stationary and axisymmetric rotating extension of the solution~\eqref{eq:seed} is the hairy Kerr black hole~\cite{Contreras2021}. Unlike some rotating extensions obtained through the Newman--Janis algorithm, this solution follows directly from the gravitational decoupling construction. In Boyer--Lindquist coordinates, its line element can be expressed in the Carter form
\begin{eqnarray}\label{eq:hairy_kerr_metric}
	ds^2 &=& g_{tt}\,dt^2+g_{rr}\,dr^2
	+g_{\theta\theta}\,d\theta^2+g_{\phi\phi}\,d\phi^2
	+2g_{t\phi}\,dt\,d\phi \nonumber\\
	&=&-\left(\frac{\Delta-a^2\sin^2\theta}{\Sigma}\right)dt^2
	+\frac{\Sigma}{\Delta}\,dr^2
	+\Sigma\,d\theta^2 
	+\sin^2\theta\left[
	\Sigma+a^2\sin^2\theta
	\left(2-\frac{\Delta-a^2\sin^2\theta}{\Sigma}\right)
	\right]d\phi^2 \nonumber\\
	&&-2a\sin^2\theta
	\left(1-\frac{\Delta-a^2\sin^2\theta}{\Sigma}\right)
	dt\,d\phi ,
\end{eqnarray}
where the metric functions are given by
\begin{eqnarray}\label{eq:delta_sigma}
	\Delta &=& r^2+a^2-2Mr
	+\alpha r^2e^{-r/(M-l_0/2)},\\
	\Sigma &=& r^2+a^2\cos^2\theta .
\end{eqnarray}
Here $a\equiv J/M$ is the spin parameter of the black hole, with $J$ denoting its angular momentum. The function $\Delta(r)$ determines the horizon structure, while $\Sigma$ describes the radial and angular dependence of the rotating geometry. In particular, the function $\Delta$ can be written as
\begin{equation}\label{eq:mass_function}
	\Delta=r^2+a^2-2r\,m(r),
	\qquad
	m(r)=M-\frac{\alpha}{2}r\,e^{-r/(M-l_0/2)},
\end{equation}
where $m(r)$ is an effective radial mass function. Thus, the hairy Kerr metric can be viewed as a Kerr-like geometry with a radially varying mass function. When $\alpha=0$, $m(r)=M$, and the standard Kerr metric is recovered. More importantly, the hair modifies only the radial metric function $\Delta(r)$, leaving the angular structure encoded in $\Sigma$ unchanged. Since the metric retains the Carter form, the Hamilton--Jacobi equation remains separable, allowing the geodesic equations to be written in first-order form. This property is essential for the analysis of bound and resonant orbits in the following sections.

The event horizon is determined by the condition $g^{rr}=0$. Since $g^{rr}=\Delta/\Sigma$, the horizon radii correspond to the positive real roots of
\begin{equation}\label{eq:horizon_condition}
	\Delta(r)=r^2+a^2-2Mr
	+\alpha r^2e^{-r/(M-l_0/2)}=0.
\end{equation}
For nonzero $\alpha$, this transcendental equation generally does not admit an analytical solution, and the horizon radii must be obtained numerically. In the Kerr limit, $\alpha=0$, the two horizons reduce to
$r_{\pm}=M\pm\sqrt{M^2-a^2}$.
For nonzero hair, the exponential correction modifies the horizon function and consequently shifts the horizon locations. Although this correction decays exponentially at large $r$, it can significantly affect the geometry in the near-horizon region.

For a given set of black hole parameters, the horizon structure is characterized by a critical value of the hair parameter, $\alpha_c$. In the parameter range considered here, the spacetime possesses distinct inner and outer horizons for $0\leq\alpha<\alpha_c$. At $\alpha=\alpha_c$, the two horizons coincide, corresponding to an extremal black hole, whereas no positive real root of Eq.~\eqref{eq:horizon_condition} exists for $\alpha>\alpha_c$, indicating the absence of an event horizon. The extremal configuration is determined by the simultaneous conditions
\begin{equation}\label{eq:extremal_conditions}
	\Delta(r)=0,\qquad \Delta'(r)=0.
\end{equation}
These equations must be solved numerically for the exponential form of $\Delta(r)$. Throughout this work, we restrict our attention to the black hole parameter space, $0\leq\alpha\leq\alpha_c$, with $a<M$ and $l_0<2M$. 

We now turn to the geodesic motion of massive test particles in the hairy Kerr spacetime. The gravitational-wave sources considered in this work are EMRIs, consisting of a stellar-mass compact object of mass $\mu$ orbiting a supermassive hairy Kerr black hole of mass $M$. The mass ratio $\mu/M$ is typically in the range $10^{-4}$--$10^{-7}$~\cite{AmaroSeoane:2018}, allowing the secondary object to be treated as a test particle moving in the background geometry. The stationarity and axisymmetry of the spacetime imply two conserved quantities along a geodesic: the specific energy $E$ and the specific axial angular momentum $L_z$. In addition, the separability of the Hamilton--Jacobi equation gives rise to a third conserved quantity, the Carter constant $Q$~\cite{Carter1968}. To derive the equations of motion, we adopt the following separable ansatz for Hamilton's principal function~\cite{Chandrasekhar1983}:
\begin{equation}
	S=-Et+L_z\phi+S_r(r)+S_\theta(\theta).
\end{equation}
Substituting this ansatz into the Hamilton--Jacobi equation and separating the radial and angular variables, we obtain the radial and polar potentials
\begin{equation}\label{eq:R_potential}
	R(r)=
	\left[(r^2+a^2)E-aL_z\right]^2
	-\Delta(r)\left[r^2+(L_z-aE)^2+Q\right],
\end{equation}
and
\begin{equation}\label{eq:Theta_potential}
	\Theta(\theta)=
	Q-\left[
	a^2(1-E^2)+\frac{L_z^2}{\sin^2\theta}
	\right]\cos^2\theta.
\end{equation}
The radial potential $R(r)$ governs the radial motion, whereas $\Theta(\theta)$ determines the polar motion. An important feature of these expressions is that the hair parameter enters only through $\Delta(r)$ in the radial potential, while the polar potential retains exactly the same form as in the Kerr spacetime. Consequently, the radial dynamics are directly modified by the hairy deformation, whereas the polar dynamics retain their Kerr-like structure for given values of the conserved quantities.

The resulting first-order geodesic equations for the radial and polar coordinates are
\begin{eqnarray}
	\Sigma^2\dot{r}^{\,2}&=&R(r),
	\label{eq:radial_motion}\\
	\Sigma^2\dot{\theta}^{\,2}&=&\Theta(\theta),
	\label{eq:theta_motion}
\end{eqnarray}
where an overdot denotes differentiation with respect to the particle's proper time $\tau$. The azimuthal and temporal equations can be written in the separated forms~\cite{Schmidt2002}
\begin{equation}
	\Sigma\dot{\phi}
	=\Phi_r(r)+\Phi_\theta(\theta),
	\label{eq:phi_motion}
\end{equation}
and
\begin{equation}
	\Sigma\dot{t}
	=T_r(r)+T_\theta(\theta),
	\label{eq:t_motion}
\end{equation}
where
\begin{eqnarray}
	\Phi_r(r)&=&aE\left(\frac{r^2+a^2}{\Delta}-1\right)
	-\frac{a^2L_z}{\Delta}, \\
	\Phi_\theta(\theta)&=&L_z\csc^2\theta,
	\label{eq:Phi_decomposition}
\end{eqnarray}
and
\begin{eqnarray}
	T_r(r)&=&E\frac{(r^2+a^2)^2}{\Delta}
	+aL_z\left(1-\frac{r^2+a^2}{\Delta}\right), \\
	T_\theta(\theta)&=&-a^2E\sin^2\theta.
	\label{eq:T_decomposition}
\end{eqnarray}
Here, $\Phi_r$ and $\Phi_\theta$ describe the radial and polar contributions to the azimuthal motion, respectively, while $T_r$ and $T_\theta$ represent the corresponding contributions to the temporal motion. To further decouple the radial and polar dynamics, we introduce the Mino time parameter $\lambda$, defined by $d\lambda=d\tau/\Sigma$~\cite{Mino2003}. In terms of this parameter, the geodesic equations become
\begin{eqnarray}
		\left(\frac{dr}{d\lambda}\right)^2&=&R(r),\\
		\left(\frac{d\theta}{d\lambda}\right)^2&=&\Theta(\theta),\label{eom-theta} \\
		\frac{d\phi}{d\lambda}
		&=&\Phi_r(r)+\Phi_\theta(\theta),\\
		\frac{dt}{d\lambda}
		&=&T_r(r)+T_\theta(\theta).
	\label{eq:mino_eqs}
\end{eqnarray}
The use of Mino time separates the radial and polar equations, making it particularly convenient to characterize bound orbits and their fundamental frequencies. All four equations retain their Kerr forms in the limit $\alpha=0$, while the hairy deformation modifies the radial dynamics through $\Delta(r)$.

As a reference for the stability of bound orbits, we further consider equatorial circular motion. For equatorial orbits, $\theta=\pi/2$ and $Q=0$, and the radial potential~\eqref{eq:R_potential} reduces to
\begin{equation}\label{eq:equatorial_R}
	R(r)=\left[E(r^2+a^2)-aL_z\right]^2
	-\Delta(r)\left[r^2+(L_z-aE)^2\right].
\end{equation}
A circular orbit at a fixed radius is characterized by the conditions
\begin{equation}\label{eq:circular_conditions}
	R(r)=0,\qquad
	\frac{dR(r)}{dr}=0,
\end{equation}
which determine the specific energy $E$ and axial angular momentum $L_z$ as functions of the orbital radius. The stability of these circular orbits is determined by the second derivative of the radial potential. In particular, the ISCO corresponds to the marginally stable circular orbit and satisfies
\begin{equation}\label{eq:isco_condition}
	\frac{d^2R(r)}{dr^2}=0,
\end{equation}
where the derivatives are evaluated at fixed $E$ and $L_z$. Since $\Delta(r)$ contains an exponential term, the circular-orbit and marginal-stability conditions are solved numerically. In the limit $\alpha=0$, our results recover the standard Kerr ISCO.

\begin{figure}[!t]
	\centering
	{\includegraphics[width=0.44\linewidth]{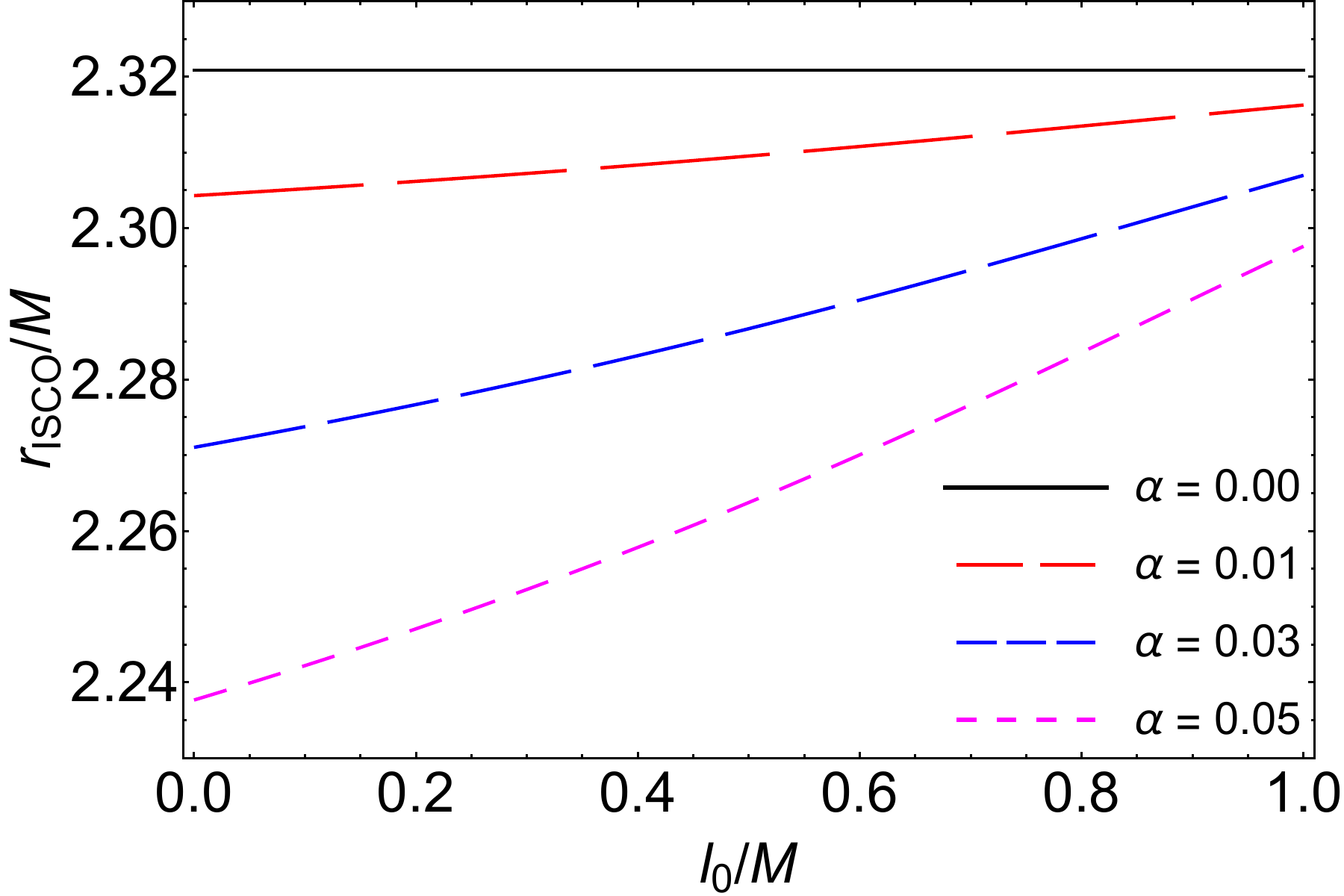}}
	{\includegraphics[width=0.44\linewidth]{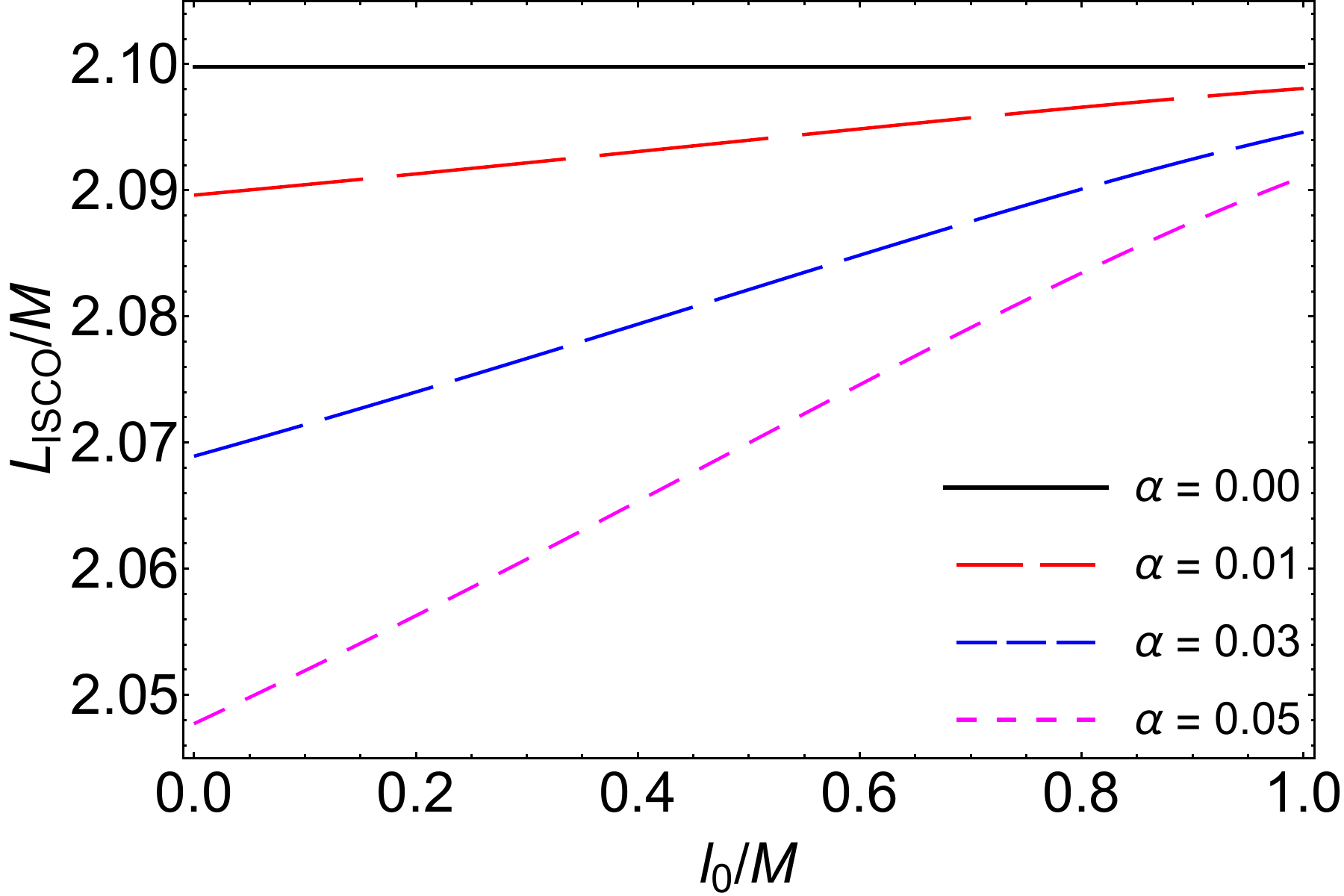}}\\
	{\includegraphics[width=0.44\linewidth]{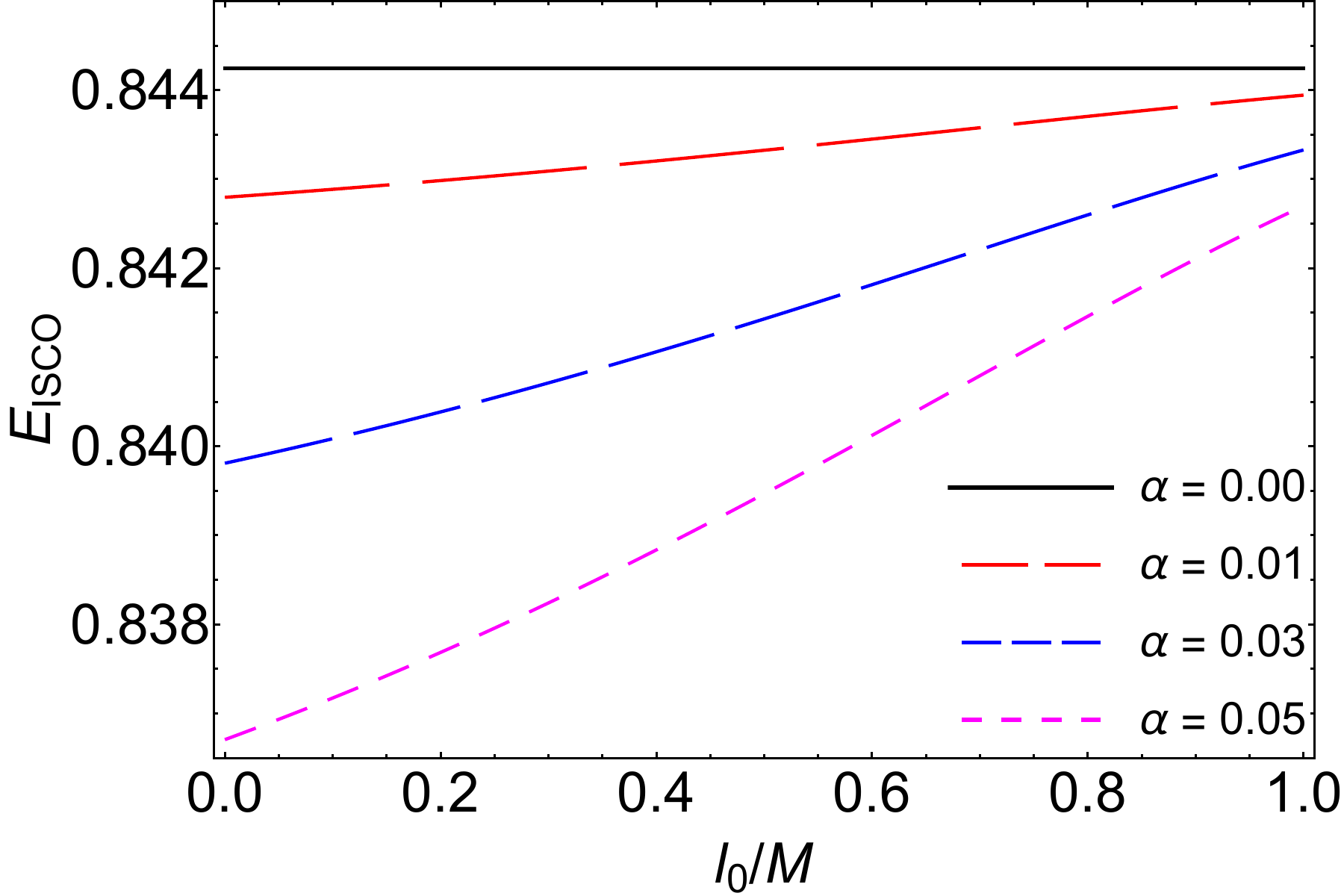}}
	\caption{The ISCO radius $r_{\rm ISCO}/M$ (upper left), specific axial angular momentum $L_{z,\rm ISCO}/M$ (upper right), and specific energy $E_{\rm ISCO}$ (lower) for equatorial circular orbits in the hairy Kerr spacetime, as functions of the primary hair $l_0/M$ for $\alpha=0$, $0.01$, $0.03$, and $0.05$, with $a=0.9M$. The horizontal $\alpha=0$ curves reproduce the Kerr values.}
	\label{plot-ISCO}
\end{figure}

Figure~\ref{plot-ISCO} shows the ISCO radius $r_{\rm ISCO}/M$, specific axial angular momentum $L_{z,\rm ISCO}/M$, and specific energy $E_{\rm ISCO}$ of equatorial circular orbits as functions of the primary hair $l_0/M$, for several values of the hair parameter $\alpha$, with the spin fixed at $a=0.9M$. To produce these curves, we solve the circular-orbit conditions~\eqref{eq:circular_conditions} together with the marginal stability condition~\eqref{eq:isco_condition} numerically, since the transcendental form of $\Delta(r)$ forbids a closed-form solution. The $\alpha=0$ curves are flat, reproducing the Kerr values, which are independent of $l_0$ because the primary hair decouples when $\alpha=0$. For $\alpha>0$, all three quantities decrease with increasing $\alpha$ at fixed $l_0/M$, so the hairy deformation moves the ISCO inward relative to Kerr. Increasing $l_0/M$ at fixed $\alpha$ has the opposite effect, raising the three quantities back toward their Kerr values, because a larger primary-hair scale softens the exponential factor $e^{-r/(M-l_0/2)}$ in $\Delta(r)$. The shifts are monotonic and approximately linear in $l_0/M$, and their magnitude grows with $\alpha$, as is seen from the increasing separation of the curves. 

\section{Bound orbits, resonances, and the mapping between orbital parameters and constants of motion}
\label{sec3}
\renewcommand{\theequation}{3.\arabic{equation}}
\setcounter{equation}{0}

In this section, we develop a systematic framework for describing generic bound timelike geodesics and resonant orbital configurations in the hairy Kerr spacetime. A central challenge arises from the transcendental form of the radial potential, which prevents the direct use of the standard root-factorization approach adopted for Kerr geodesics. To overcome this difficulty, we factor out the two radial turning points and construct a regular evolution equation for the radial phase that is suitable for numerical integration. We then establish an algebraic mapping between the orbital parameters $(p,e,z_1)$ and the constants of motion $(E,\tilde L_z,\tilde Q)$. Using the resulting geodesic solutions, we calculate the fundamental orbital frequencies, identify resonances, and determine the separatrix separating stable bound motion from plunging orbits.

\subsection{Parameterization of geodesic motion}

Following the standard parameterization of bound Kerr geodesics~\cite{Schmidt2002,FujitaHikida2009}, we describe the radial motion in terms of the semi-latus rectum $p$ and eccentricity $e$. The radial coordinate is expressed as
\begin{equation}
	r(\chi_r)=\frac{pM}{1+e\cos\chi_r},
	\label{eq:r_param}
\end{equation}
where $\chi_r$ is the radial phase, which increases by $2\pi$ during one complete radial oscillation. The two radial turning points are given by
\begin{equation}
	r_1=\frac{pM}{1-e},\qquad
	r_2=\frac{pM}{1+e},
	\label{eq:turning_points}
\end{equation}
corresponding to the apoapsis ($\chi_r=\pi$) and periapsis ($\chi_r=0$), respectively. Thus, the radial motion is confined to $r_2\leq r\leq r_1$, with $R(r)>0$ in the interior of this interval and $R(r_1)=R(r_2)=0$ at its boundaries.

An important feature of the hairy Kerr spacetime is the nonpolynomial structure of its radial potential. In Kerr spacetime, the radial potential is a quartic polynomial and admits a factorization in terms of its four radial roots. Similar factorizations can also be obtained for certain deformed black hole geometries with rational radial functions, such as the Konoplya--Zhidenko metric~\cite{KonoplyaRezzollaZhidenko2016}. However, the exponential dependence of $\Delta(r)$ in the hairy Kerr spacetime makes the radial potential transcendental, so that a finite polynomial root factorization is generally unavailable. This complicates the direct numerical integration of the radial geodesic equation, particularly near the radial turning points. To address this issue, we exploit the fact that the two physical radial turning points are known once $(p,e)$ are specified. For a stable bound orbit with distinct turning points, these two roots can be factored out exactly, allowing us to write
\begin{equation}
	R(r)=(1-E^2)(r_1-r)(r-r_2)\mathcal{W}(r),
	\label{eq:factorization}
\end{equation}
where the prefactor $(1-E^2)$ is fixed by the asymptotic behavior $R(r)\sim -(1-E^2)r^4$ as $r\rightarrow\infty$. The remaining function $\mathcal{W}(r)$ contains the radial structure that cannot, in general, be expressed in terms of a finite set of polynomial roots. For stable bound motion away from the separatrix, $\mathcal{W}(r)$ is smooth and positive throughout the allowed radial interval. In the Kerr limit, it reduces to $(r-r_3)(r-r_4)$, where $r_3$ and $r_4$ are the two inner roots of the radial potential. Thus, this factorization isolates the known turning-point behavior while retaining the full metric dependence in a single smooth function.

The radial phase evolution follows from the radial geodesic equation in Mino time $\lambda$. Using Eq.~\eqref{eq:r_param}, we obtain
\begin{equation}
	\frac{d\chi_r}{d\lambda}
	=
	\frac{d\chi_r}{dr}\frac{dr}{d\lambda}
	=
	\sqrt{R\big(r(\chi_r)\big)}
	\frac{u^2}{pMe|\sin\chi_r|},
	\label{eq:dchirdlambda_general}
\end{equation}
where
\begin{equation}
	u=1+e\cos\chi_r.
\end{equation}
The absolute value ensures that $\chi_r$ increases monotonically throughout the radial cycle, including the portions where $dr/d\lambda$ changes sign. Although both the numerator and denominator vanish at the radial turning points, this apparent $0/0$ behavior can be removed analytically using Eq.~\eqref{eq:factorization} and the identity
\begin{equation}
	(r_1-r)(r-r_2)
	=
	\frac{(pMe)^2\sin^2\chi_r}{(1-e^2)u^2}.
	\label{eq:turning_identity}
\end{equation}
Consequently, the radial phase equation takes the regular form
\begin{equation}
	\frac{d\chi_r}{d\lambda}
	=
	\sqrt{(1-E^2)\mathcal{W}\big(r(\chi_r)\big)}
	\frac{1+e\cos\chi_r}{\sqrt{1-e^2}}.
	\label{eq:dchirdlambda_regular}
\end{equation}
This expression is finite and strictly positive over the entire radial cycle for a stable bound orbit, since $u>0$ and $\mathcal{W}(r)>0$ on the allowed radial interval. It is therefore suitable for numerical integration without introducing special treatments at the turning points. In particular, the regularized equation can be integrated continuously across the apoapsis and periapsis without manually switching the sign of the radial velocity.

For the hairy Kerr spacetime, $\mathcal{W}(r)$ is evaluated numerically from Eq.~\eqref{eq:factorization} with $r\in(r_2,r_1)$.
Its endpoint values are obtained by applying L'H\^opital's rule:
\begin{eqnarray}
	\mathcal{W}(r_2)
	&=&
	\frac{R'(r_2)}{(1-E^2)(r_1-r_2)},\\
	\mathcal{W}(r_1)
	&=&
	-\frac{R'(r_1)}{(1-E^2)(r_1-r_2)}.
	\label{eq:W_endpoints}
\end{eqnarray}
Both expressions are positive for simple turning points of a stable bound orbit, for which $R'(r_2)>0$ and $R'(r_1)<0$. At the separatrix, the inner turning point becomes a double root and the corresponding endpoint value vanishes. Equation~\eqref{eq:dchirdlambda_regular} is the form adopted in our numerical calculations.

We next consider the polar motion. Introducing $\mathscr{Z}=\cos\theta$, the polar potential~\eqref{eq:Theta_potential} can be expressed in the factorized form~\cite{Schmidt2002,FujitaHikida2009}
\begin{equation}
	\Theta(\theta)
	=
	\frac{z_1^2-\mathscr{Z}^2}{1-\mathscr{Z}^2}
	\left[z_2^2-a^2(1-E^2)\mathscr{Z}^2\right],
	\label{eq:theta_factorized}
\end{equation}
where
\begin{eqnarray}
	z_2^2
	&=&
	a^2(1-E^2)+\frac{L_z^2}{1-z_1^2},\\
	Q&=&z_1^2z_2^2.
	\label{eq:z2_dimensional}
\end{eqnarray}
Here, $z_1=\cos\theta_{\rm min}$ determines the polar turning points $\mathscr{Z}=\pm z_1$ and characterizes the orbital inclination. The equatorial limit corresponds to $z_1=0$, whereas $z_1\rightarrow1$ approaches a polar orbit. The auxiliary parameter $z_2$ characterizes the second factor in the polar potential and provides a convenient parameterization that remains well defined in the nonrotating limit $a\rightarrow0$. Since the polar potential retains its Kerr form in the hairy Kerr spacetime, the hairy deformation does not introduce additional terms into the polar phase equation.

We therefore introduce the polar phase $\chi_\theta$ through
\begin{equation}
	\cos\theta=z_1\cos\chi_\theta,
	\label{eq:theta_param}
\end{equation}
so that $\theta$ oscillates between $\theta_{\rm min}$ and $\pi-\theta_{\rm min}$. Substituting this parameterization into the polar geodesic equation~\eqref{eom-theta} yields
\begin{equation}
	\frac{d\chi_\theta}{d\lambda}
	=
	\sqrt{
		z_2^2-a^2(1-E^2)z_1^2\cos^2\chi_\theta
	}.
	\label{eq:chitheta}
\end{equation}
Together, Eqs.~\eqref{eq:dchirdlambda_regular} and \eqref{eq:chitheta} provide regular phase equations for the radial and polar motions.

\subsection{Mapping between orbital parameters and constants of motion}

The parameterization introduced above provides a convenient description of the orbital geometry, but the geodesic equations and orbital frequencies are determined by the constants of motion. We therefore establish the inverse mapping from $(p,e,z_1)$ to $(E,\tilde L_z,\tilde Q)$. The key observation is that, although the radial potential is transcendental in the hairy Kerr spacetime, its dependence on the energy and angular momentum remains quadratic. This allows us to determine the constants of motion algebraically from the radial and polar turning-point conditions, without requiring an explicit factorization of the radial potential into all its roots.

Throughout this subsection, we introduce dimensionless quantities by normalizing all dimensional parameters with the black hole mass $M$:
\begin{equation}
	\begin{gathered}
		\tilde r=\frac{r}{M},\qquad
		\tilde a=\frac{a}{M},\qquad
		\tilde l_0=\frac{l_0}{M},\qquad
		\tilde L_z=\frac{L_z}{M},\qquad
		\tilde Q=\frac{Q}{M^2}.
	\end{gathered}
	\label{eq:dimensionless}
\end{equation}
The specific energy $E$ and the hair parameter $\alpha$ are already dimensionless. In terms of these variables, the dimensionless radial function becomes
\begin{equation}
	\tilde\Delta(\tilde r)
	=
	\tilde r^2+\tilde a^2-2\tilde r
	+\alpha\tilde r^2
	e^{-\tilde r/(1-\tilde l_0/2)}.
	\label{eq:dimensionless_Delta}
\end{equation}
The polar turning-point condition $\Theta(\theta_{\rm min})=0$ allows us to express the dimensionless Carter constant in terms of $E$ and $\tilde L_z$:
\begin{equation}
	\tilde Q
	=
	z_1^2
	\left[
	\tilde a^2(1-E^2)
	+\frac{\tilde L_z^2}{1-z_1^2}
	\right].
	\label{eq:Q_from_z1}
\end{equation}
Thus, once $z_1$ is specified, $\tilde Q$ is no longer an independent unknown. Substituting Eq.~\eqref{eq:Q_from_z1} into the dimensionless radial potential $\tilde R\equiv R/M^4$, we obtain a quadratic expression in $E$ and $\tilde L_z$:
\begin{equation}
	\tilde R(\tilde r)
	=
	\tilde f(\tilde r)E^2
	-2\tilde g(\tilde r)E\tilde L_z
	-\tilde h(\tilde r)\tilde L_z^2
	-\tilde d(\tilde r),
	\label{eq:R_quadratic_ELQ}
\end{equation}
where the coefficient functions are
\begin{eqnarray}
	\tilde f(\tilde r)
	&=&
	(\tilde r^2+\tilde a^2)^2
	-\tilde a^2(1-z_1^2)\tilde\Delta,
	\label{eq:f}\\
	\tilde g(\tilde r)
	&=&
	\tilde a(\tilde r^2+\tilde a^2-\tilde\Delta),
	\label{eq:g}\\
	\tilde h(\tilde r)
	&=&
	\frac{\tilde\Delta}{1-z_1^2}-\tilde a^2,
	\label{eq:h}\\
	\tilde d(\tilde r)
	&=&
	(\tilde r^2+\tilde a^2z_1^2)\tilde\Delta.
	\label{eq:d}
\end{eqnarray}
These expressions follow directly from the separable form of the radial potential and do not require $\tilde\Delta$ to be polynomial. In the Kerr limit $\alpha=0$, they reduce to the corresponding Kerr coefficient functions.

For a prescribed $(p,e,z_1)$, the radial turning points are fixed by Eq.~\eqref{eq:turning_points}, with $\tilde r_i=r_i/M$ ($i=1,2$). The remaining unknowns, $E$ and $\tilde L_z$, are determined by imposing the two radial turning-point conditions,
\begin{equation}
	\tilde R(\tilde r_1)=\tilde R(\tilde r_2)=0.
\end{equation}
Defining $\tilde f_i=\tilde f(\tilde r_i)$ and analogously for the other coefficient functions, these conditions become
\begin{eqnarray}
	\tilde f_1E^2
	-2\tilde g_1E\tilde L_z
	-\tilde h_1\tilde L_z^2
	-\tilde d_1
	&=&0,
	\label{eq:tp1}\\
	\tilde f_2E^2
	-2\tilde g_2E\tilde L_z
	-\tilde h_2\tilde L_z^2
	-\tilde d_2
	&=&0.
	\label{eq:tp2}
\end{eqnarray}

Following the algebraic elimination procedure of Schmidt~\cite{Schmidt2002}, we introduce the combinations
\begin{eqnarray}
	\kappa
	&\equiv&
	\tilde d_1\tilde h_2-\tilde d_2\tilde h_1,
	\nonumber\\
	\epsilon
	&\equiv&
	\tilde d_1\tilde g_2-\tilde d_2\tilde g_1,
	\nonumber\\
	\varrho
	&\equiv&
	\tilde f_1\tilde h_2-\tilde f_2\tilde h_1,
	\nonumber\\
	\delta
	&\equiv&
	\tilde f_1\tilde g_2-\tilde f_2\tilde g_1,
	\nonumber\\
	\sigma
	&\equiv&
	\tilde g_1\tilde h_2-\tilde g_2\tilde h_1.
	\label{eq:determinants}
\end{eqnarray}
These combinations reduce the two turning-point equations to an algebraic equation for the energy. The orbital orientation is specified by
\begin{equation}
	D\equiv\operatorname{sgn}(\tilde L_z),
	\label{eq:D_definition}
\end{equation}
where $D=+1$ and $D=-1$ correspond to prograde and retrograde motion, respectively, for $\tilde a>0$. Eliminating the mixed and quadratic angular-momentum terms, we obtain
\begin{equation}
	E^2
	=
	\frac{
		\kappa\varrho+2\epsilon\sigma
		-2D\sqrt{
			\sigma\left(
			\sigma\epsilon^2+\varrho\epsilon\kappa-\delta\kappa^2
			\right)
		}
	}{
		\varrho^2+4\delta\sigma
	}.
	\label{eq:E2_mapping}
\end{equation}
The physical solution is selected by the sign $D$ and the requirement that the orbit be future-directed and bound. In particular, the selected solution must satisfy $E>0$, $E^2<1$, and the positivity of the radial potential between the two turning points. These conditions are imposed when selecting the physical branch of Eq.~\eqref{eq:E2_mapping}.

Once $E$ is determined, $\tilde L_z$ follows from either turning-point equation:
\begin{equation}
	\tilde L_z
	=
	-\frac{\tilde g_iE}{\tilde h_i}
	+
	D\sqrt{
		\frac{\tilde g_i^2E^2}{\tilde h_i^2}
		+
		\frac{\tilde f_iE^2-\tilde d_i}{\tilde h_i}
	},
	\label{eq:Lz_mapping}
\end{equation}
where $i=1$ or $2$. In exact arithmetic, both choices give the same angular momentum. In our numerical implementation, we evaluate $\tilde L_z$ independently at the two radial turning points and compare the resulting values. Their agreement provides an internal consistency check on the algebraic solution. The dimensionless Carter constant $\tilde Q$ is subsequently obtained from Eq.~\eqref{eq:Q_from_z1}, completing the mapping from $(p,e,z_1)$ to $(E,\tilde L_z,\tilde Q)$.

The above construction applies to eccentric orbits with distinct radial turning points. For circular orbits, the two turning points coincide, and the mapping must instead be obtained from the circular-orbit conditions $R(r_0)=R'(r_0)=0$. Similarly, the exactly polar limit requires taking $z_1\rightarrow1$ with the appropriate limiting behavior of $\tilde L_z$, rather than directly substituting $z_1=1$ into the above expressions.

It is worth emphasizing that the algebraic mapping in Eqs.~\eqref{eq:E2_mapping} and \eqref{eq:Lz_mapping} does not depend on the explicit functional form of $\Delta(r)$. It applies to separable axisymmetric spacetimes whose radial potential is quadratic in $E$ and $\tilde L_z$, provided the corresponding turning-point equations admit a regular solution. The hairy deformation enters only through the coefficient functions in Eqs.~\eqref{eq:f}--\eqref{eq:d}. Consequently, the nonpolynomial structure of the hairy Kerr radial potential does not prevent an algebraic determination of the constants of motion. This feature allows us to retain the standard Kerr-based parameterization while extending the orbital analysis to the hairy Kerr geometry.

\subsection{Resonant trajectories}

Once the constants of motion have been determined, the fundamental frequencies of a bound orbit can be calculated. In Mino time, the radial and polar motions are periodic, with periods
\begin{equation}
	\Lambda_r
	=
	\int_0^{2\pi}\frac{d\chi_r}{F_r(\chi_r)},
	\qquad
	\Lambda_\theta
	=
	\int_0^{2\pi}\frac{d\chi_\theta}{F_\theta(\chi_\theta)},
	\label{eq:mino_periods}
\end{equation}
where $F_r=d\chi_r/d\lambda$ and $F_\theta=d\chi_\theta/d\lambda$ are given by Eqs.~\eqref{eq:dchirdlambda_regular} and \eqref{eq:chitheta}, respectively. The corresponding Mino-time frequencies are
\begin{equation}
	\Upsilon_r=\frac{2\pi}{\Lambda_r},
	\qquad
	\Upsilon_\theta=\frac{2\pi}{\Lambda_\theta}.
\end{equation}

The mean azimuthal and temporal rates in Mino time are defined as
\begin{equation}
	\Upsilon_\phi
	=
	\left\langle\frac{d\phi}{d\lambda}\right\rangle,
	\qquad
	\Gamma
	=
	\left\langle\frac{dt}{d\lambda}\right\rangle,
\end{equation}
where the brackets denote an average over the bound orbital motion. For generic inclined orbits, this average is taken over the radial-polar torus. Since the equations for $d\phi/d\lambda$ and $dt/d\lambda$ separate into radial and polar contributions, the torus averages can be evaluated as sums of one-dimensional averages:
\begin{eqnarray}
		\Upsilon_\phi
		&=&
		\frac{1}{\Lambda_r}
		\int_0^{2\pi}
		\frac{\Phi_r(r(\chi_r))}{F_r(\chi_r)}
		\,d\chi_r
		+
		L_z\left\langle\csc^2\theta\right\rangle_\theta,
		\\
		\Gamma
		&=&
		\frac{1}{\Lambda_r}
		\int_0^{2\pi}
		\frac{T_r(r(\chi_r))}{F_r(\chi_r)}
		\,d\chi_r
		-
		a^2E\left\langle\sin^2\theta\right\rangle_\theta.
	\label{eq:avg_factorized}
\end{eqnarray}
Here, $\Phi_r$ and $T_r$ are the radial contributions defined in Eqs.~\eqref{eq:Phi_decomposition} and \eqref{eq:T_decomposition}. The polar averages are given by
\begin{eqnarray}
		\left\langle\csc^2\theta\right\rangle_\theta
		&=&
		\frac{1}{\Lambda_\theta}
		\int_0^{2\pi}
		\frac{\csc^2\theta(\chi_\theta)}
		{F_\theta(\chi_\theta)}
		\,d\chi_\theta,
		\\
		\left\langle\sin^2\theta\right\rangle_\theta
		&=&
		\frac{1}{\Lambda_\theta}
		\int_0^{2\pi}
		\frac{\sin^2\theta(\chi_\theta)}
		{F_\theta(\chi_\theta)}
		\,d\chi_\theta,
	\label{eq:polar_averages}
\end{eqnarray}
with $\theta(\chi_\theta)=\arccos(z_1\cos\chi_\theta)$. In the equatorial limit $z_1=0$, the polar motion is frozen at $\theta=\pi/2$, and both polar averages reduce to unity. The resulting expressions therefore involve only radial averages.

Dividing the Mino-time frequencies by the mean temporal rate $\Gamma$ gives the fundamental frequencies measured with respect to coordinate time:
\begin{equation}
	\Omega_r=\frac{\Upsilon_r}{\Gamma},
	\qquad
	\Omega_\theta=\frac{\Upsilon_\theta}{\Gamma},
	\qquad
	\Omega_\phi=\frac{\Upsilon_\phi}{\Gamma}.
	\label{eq:coordinate_frequencies}
\end{equation}

A resonance occurs when two fundamental frequencies are commensurate. For a generic inclined orbit, we focus on the radial-polar resonance condition
\begin{equation}
	\frac{\Omega_\theta}{\Omega_r}
	=
	\frac{\Upsilon_\theta}{\Upsilon_r}
	=
	\frac{m}{n},
	\label{eq:theta_r_resonance}
\end{equation}
where $m$ and $n$ are coprime positive integers. In this case, the radial and polar phases return simultaneously to their initial values after $n$ radial oscillations and $m$ polar oscillations. Consequently, the orbit forms a closed curve when projected onto the meridional plane. However, this condition alone does not guarantee closure in three-dimensional space, since the azimuthal phase generally acquires an additional noncommensurate increment. A fully closed three-dimensional trajectory would require an additional rational relation involving the azimuthal frequency.

For eccentric equatorial orbits, the polar degree of freedom is absent, and the relevant resonance instead involves the radial and azimuthal frequencies. The corresponding condition is
\begin{equation}
	\frac{\Omega_\phi}{\Omega_r}
	=
	\frac{\Delta\phi}{2\pi}
	=
	\frac{m}{n},
	\label{eq:r_phi_resonance}
\end{equation}
where
\begin{equation}
	\Delta\phi
	=
	\int_0^{2\pi}
	\frac{d\phi/d\lambda}{d\chi_r/d\lambda}
	\,d\chi_r,
\end{equation}
is the azimuthal angle accumulated during one complete radial oscillation. In this case, the azimuthal phase advances by an integer multiple of $2\pi$ after $n$ radial oscillations, and the orbit closes in the equatorial plane after $m$ azimuthal revolutions. The coordinate-time period of the resulting closed orbit is
\begin{equation}
	T_{m:n}
	=
	\frac{2\pi n}{\Omega_r}
	=
	\frac{2\pi m}{\Omega_\phi}.
	\label{eq:periodic_time}
\end{equation}

To illustrate the geometry of inclined radial-polar resonances, we project the trajectories onto the meridional plane using the cylindrical coordinates
\begin{equation}
	R_\perp=r\sin\theta,
	\qquad
	z=r\cos\theta.
	\label{eq:meridional}
\end{equation}
Here, $R_\perp$ is the cylindrical distance from the symmetry axis and $z$ is the vertical coordinate. For a given set of parameters $(e,z_1,\alpha,\tilde l_0,\tilde a)$, the resonant semi-latus rectum $p_{\rm res}$ is obtained by solving Eq.~\eqref{eq:theta_r_resonance}
for inclined orbits, or Eq.~\eqref{eq:r_phi_resonance}
for equatorial orbits. Each evaluation of the frequency ratio requires determining the constants of motion and calculating the corresponding frequency integrals, which we evaluate with composite Simpson quadrature. We locate the roots by scanning the allowed range of $p$ and subsequently applying a bracketing root-finding method, such as bisection.

The resonance condition alone is insufficient to guarantee that a solution represents a physically admissible bound orbit. In particular, resonances located inside the plunging region do not correspond to stable bound trajectories. The boundary of the stable bound region is determined by the separatrix, which is associated with a homoclinic orbit approaching an unstable circular orbit at periapsis. At this boundary, the inner radial turning point becomes a double root of the radial potential, satisfying
\begin{equation}
	R(r_2)=0,
	\qquad
	R'(r_2)=0.
	\label{eq:separatrix}
\end{equation}
For a given eccentricity and set of black hole parameters, the separatrix is obtained by solving the double-root condition together with the radial turning-point conditions. We denote the corresponding critical semi-latus rectum by $p_{\rm sep}$. A resonant solution is accepted only if
\begin{equation}
	p_{\rm res}>p_{\rm sep}.
\end{equation}
This requirement ensures that the resonant orbit lies in the stable bound region rather than in the plunging region.

\begin{figure}[!t]
	\centering
	{\includegraphics[width =0.44\linewidth]{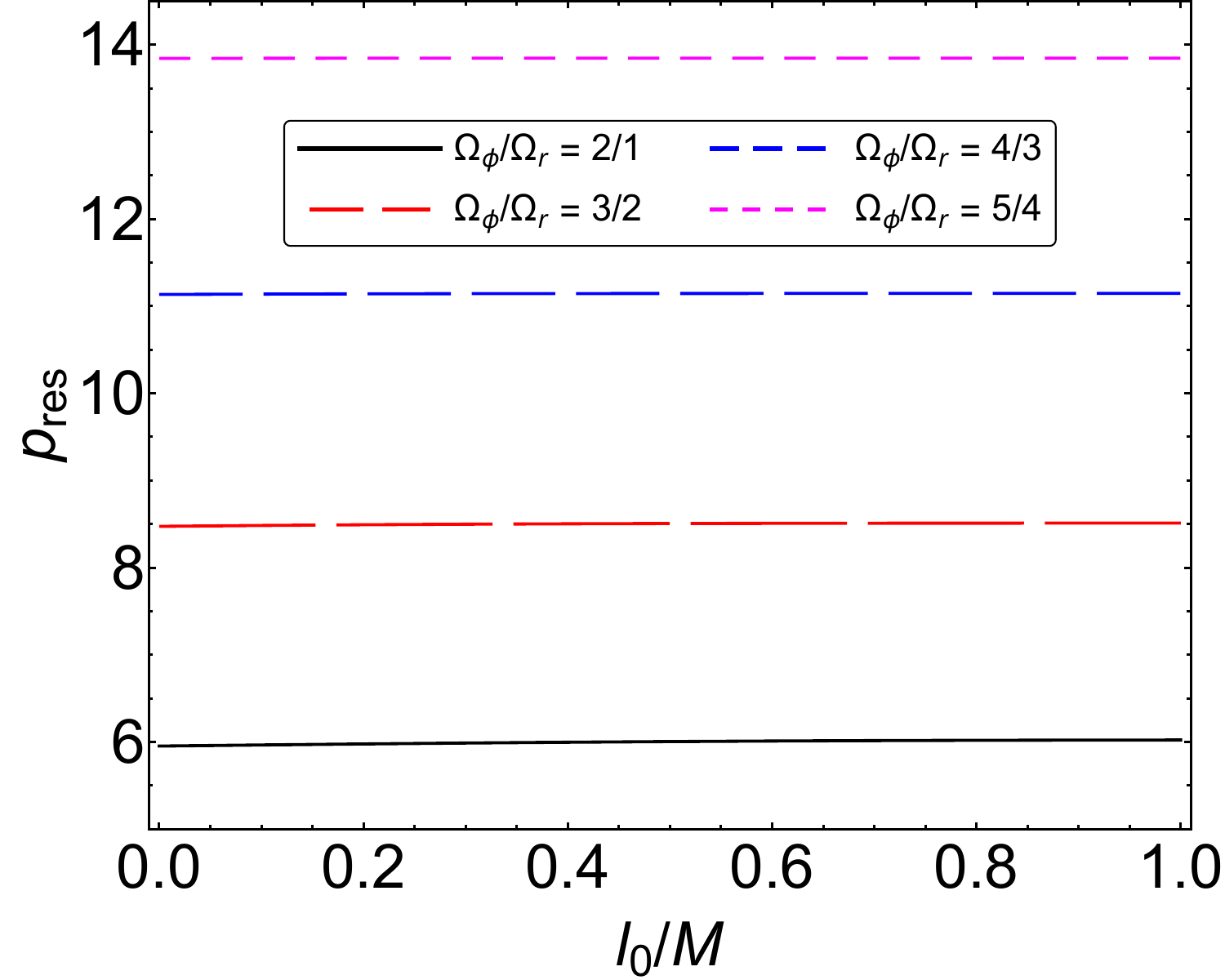}}
	{\includegraphics[width =0.44\linewidth]{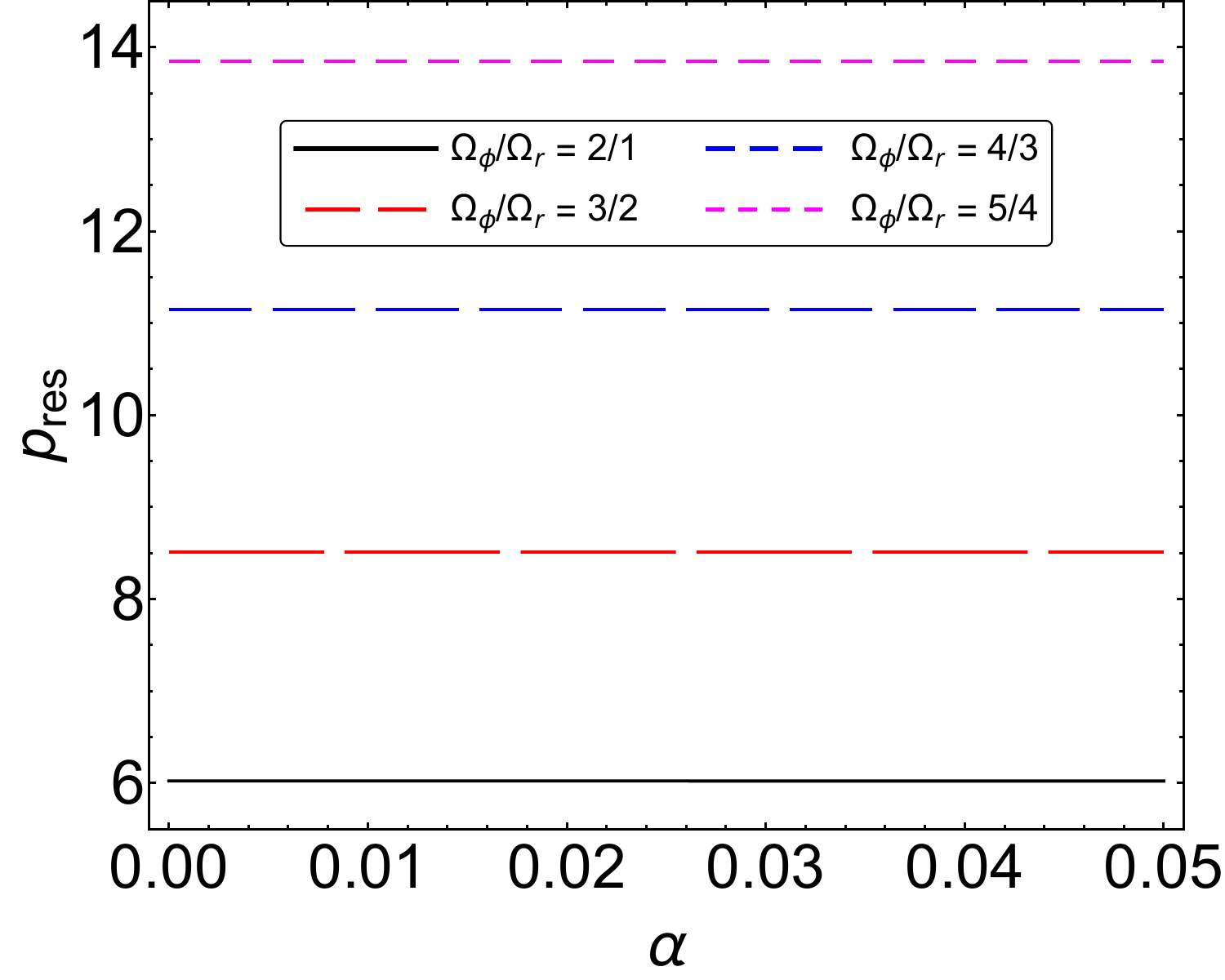}}\\
	{\includegraphics[width =0.44\linewidth]{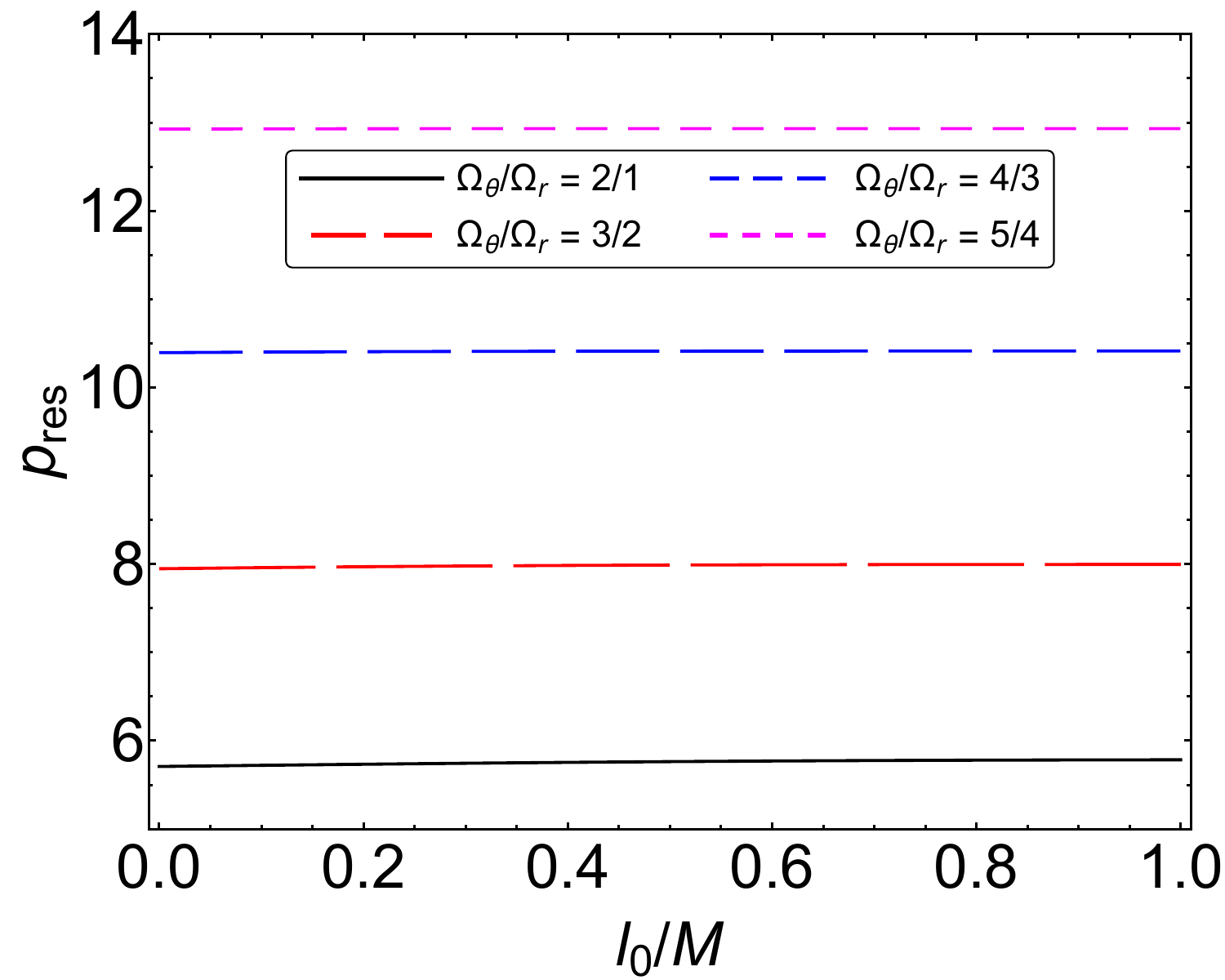}}
	{\includegraphics[width =0.44\linewidth]{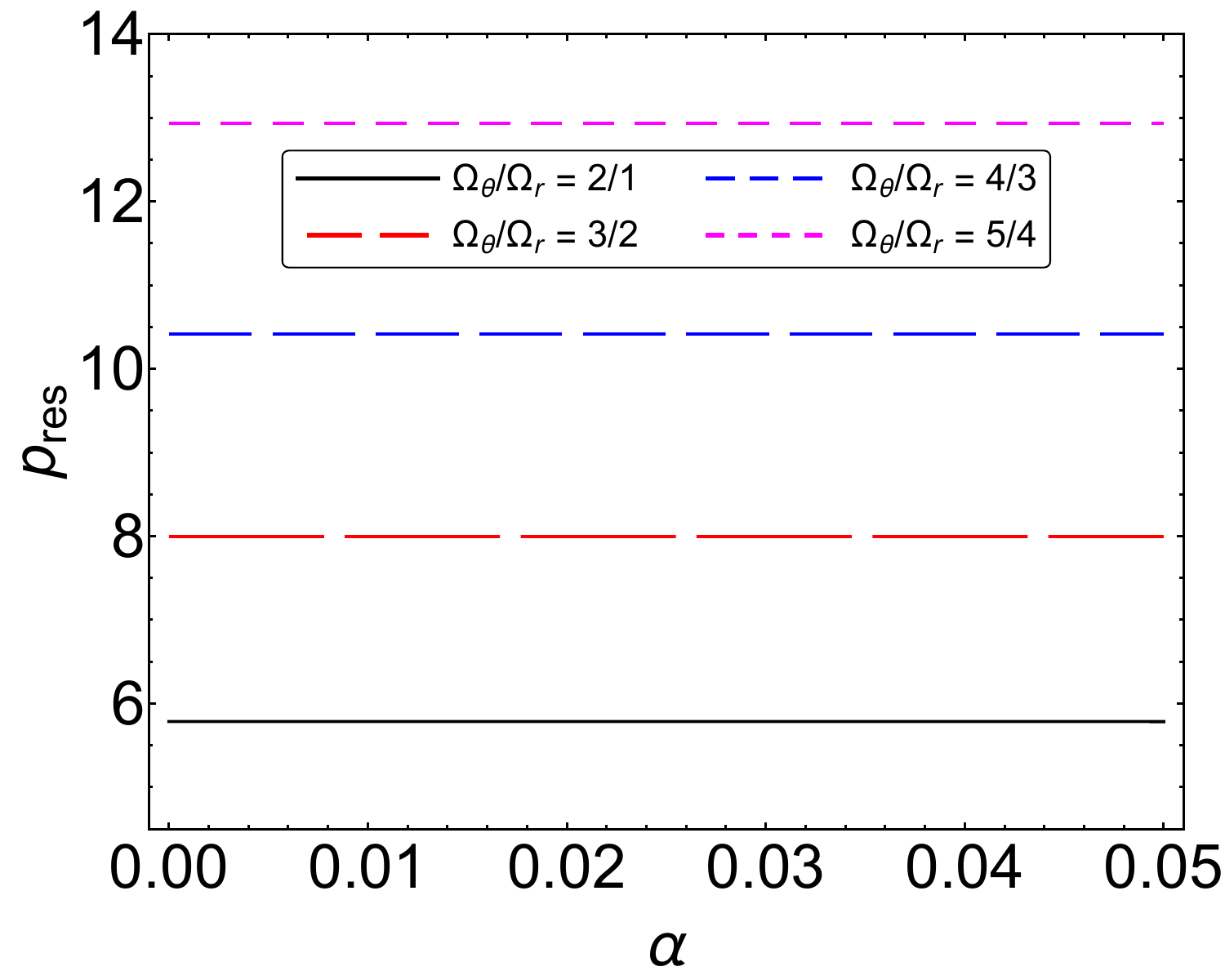}}
	\caption{Resonant semi-latus rectum $p_{\rm res}$ as a function of the hairy parameters for the resonances $2{:}1$, $3{:}2$, $4{:}3$, and $5{:}4$, with $\tilde a=0.5$ and $e=0.2$. The upper and lower rows correspond to equatorial ($z_1=0$) radial--azimuthal and inclined ($z_1=0.2$) radial--polar resonances, respectively. The left and right columns show the dependence on $l_0/M\in[0,1]$ and $\alpha\in[0,0.05]$, respectively.}
	\label{plot-pres}
\end{figure}

Figure~\ref{plot-pres} shows the resonant semi-latus rectum $p_{\rm res}$ as a function of the hairy parameters, with $\tilde a=0.5$ and $e=0.2$. The upper and lower rows correspond to equatorial ($z_1=0$) radial--azimuthal resonances $\Omega_\phi/\Omega_r=m/n$ and inclined ($z_1=0.2$) radial--polar resonances $\Omega_\theta/\Omega_r=m/n$, respectively, while the left and right columns show the dependence on $l_0/M$ and $\alpha$. Each curve is obtained by solving the resonance conditions with the numerical procedure described above, retaining only solutions with $p_{\rm res}>p_{\rm sep}$ so that the resonant orbit lies in the stable bound region. Two features are apparent. First, $p_{\rm res}$ increases monotonically with the resonance order, so higher-order resonances sample progressively larger radii. Second, the curves are nearly flat over the plotted range ($0\le\alpha\le0.05$ and $0\le l_0/M\le1$): the hairy deformation shifts the resonance locations only very weakly, with $p_{\rm res}$ increasing slightly with $l_0/M$ and remaining essentially constant in $\alpha$. This weak sensitivity reflects the small magnitude of the deformation in this parameter range and indicates that the resonance structure, while robust, responds only delicately to the hairy parameters.

\begin{figure}[!t]
	\centering
	{\includegraphics[width =0.44\linewidth]{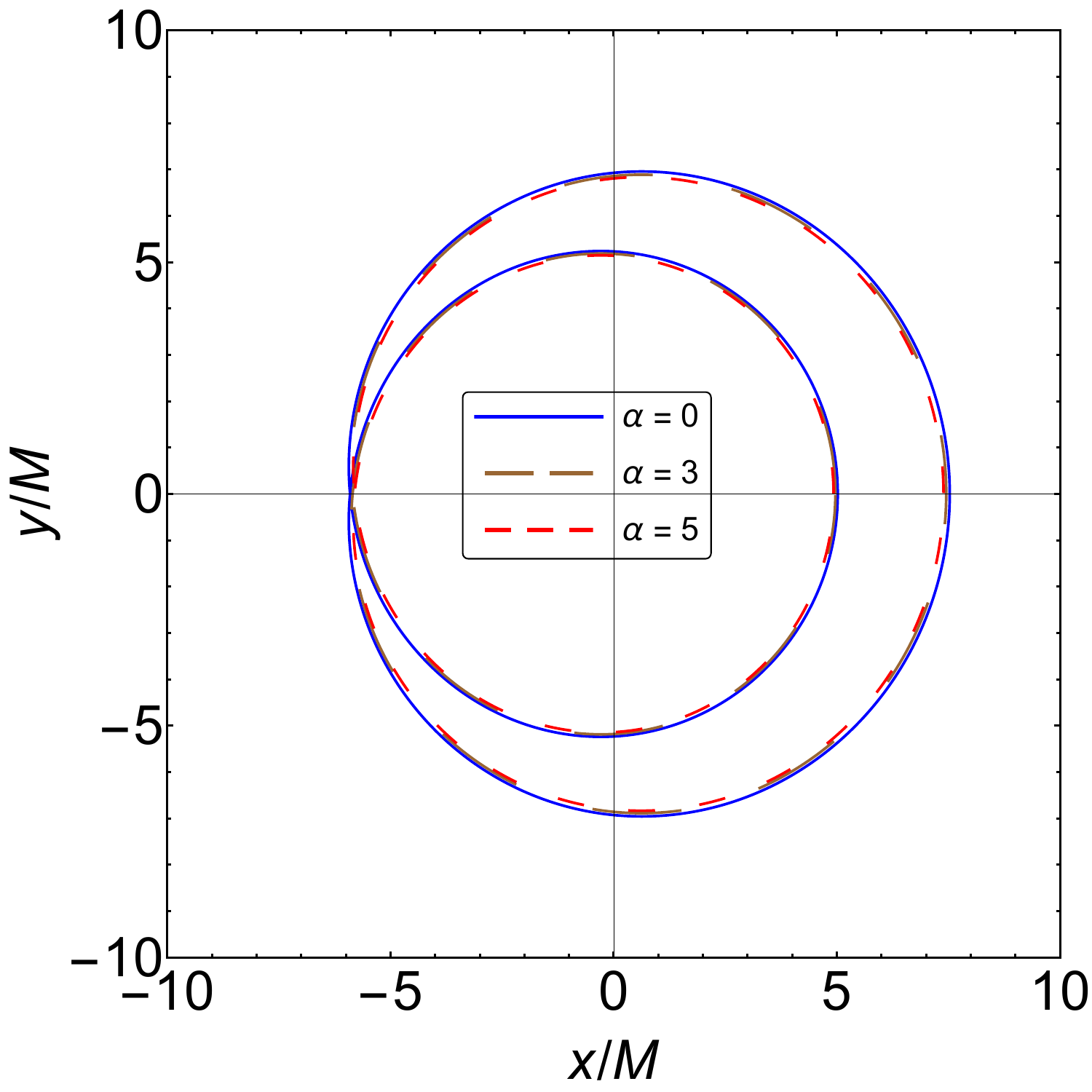}}
	{\includegraphics[width =0.44\linewidth]{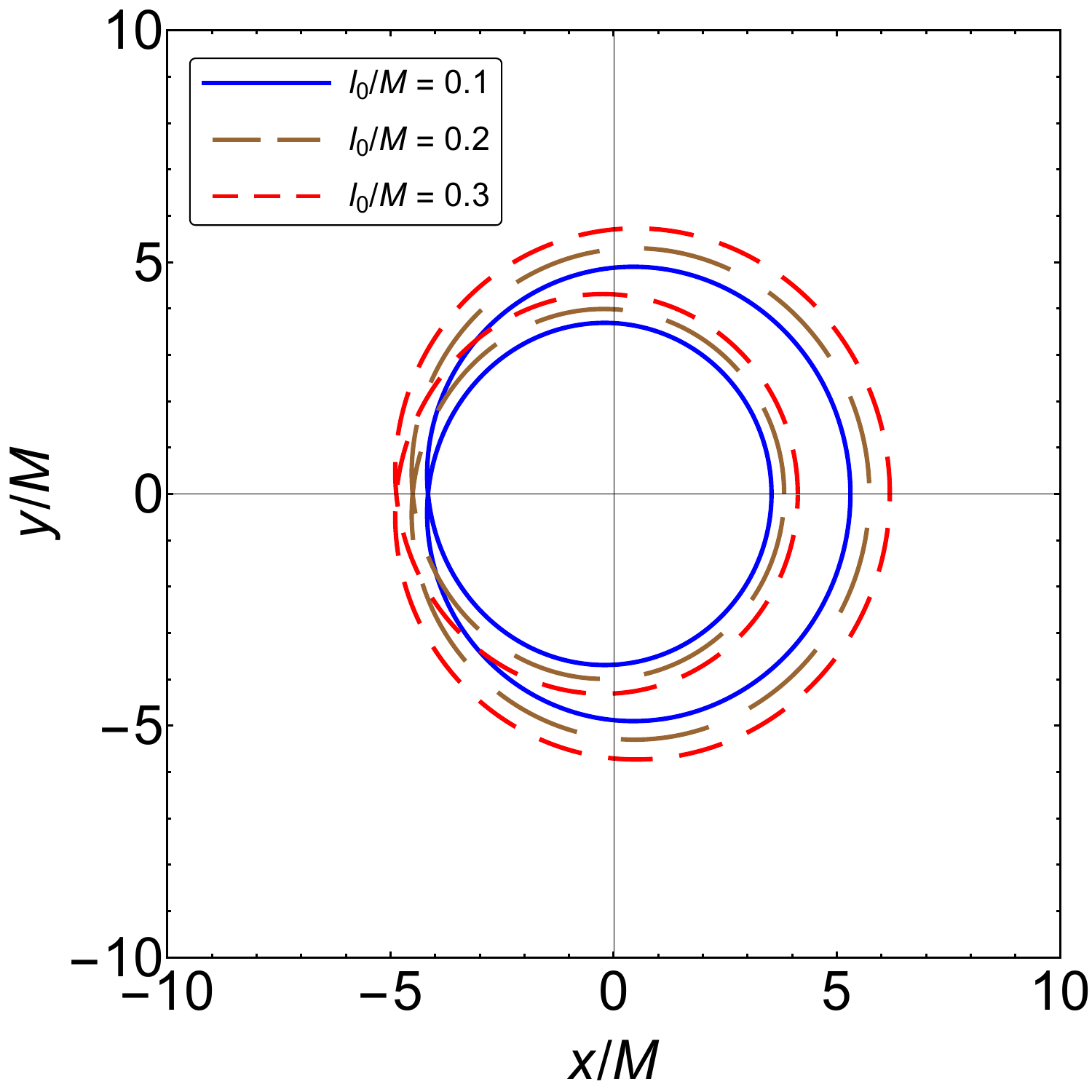}}
	\caption{Equatorial $2{:}1$ radial--azimuthal resonant trajectories in the hairy Kerr spacetime with $\tilde a=0.5$ and $e=0.2$. The left panel fixes $l_0/M=1.0$ and shows the orbit for $\alpha=0$, $3$, and $5$, while the right panel fixes $\alpha=1.0$ and shows the orbit for $l_0/M=0.1$, $0.2$, and $0.3$.}
	\label{plot-equatorial-orbit}
\end{figure}

\begin{figure}[!t]
	\centering
	\includegraphics[width =0.8\linewidth]{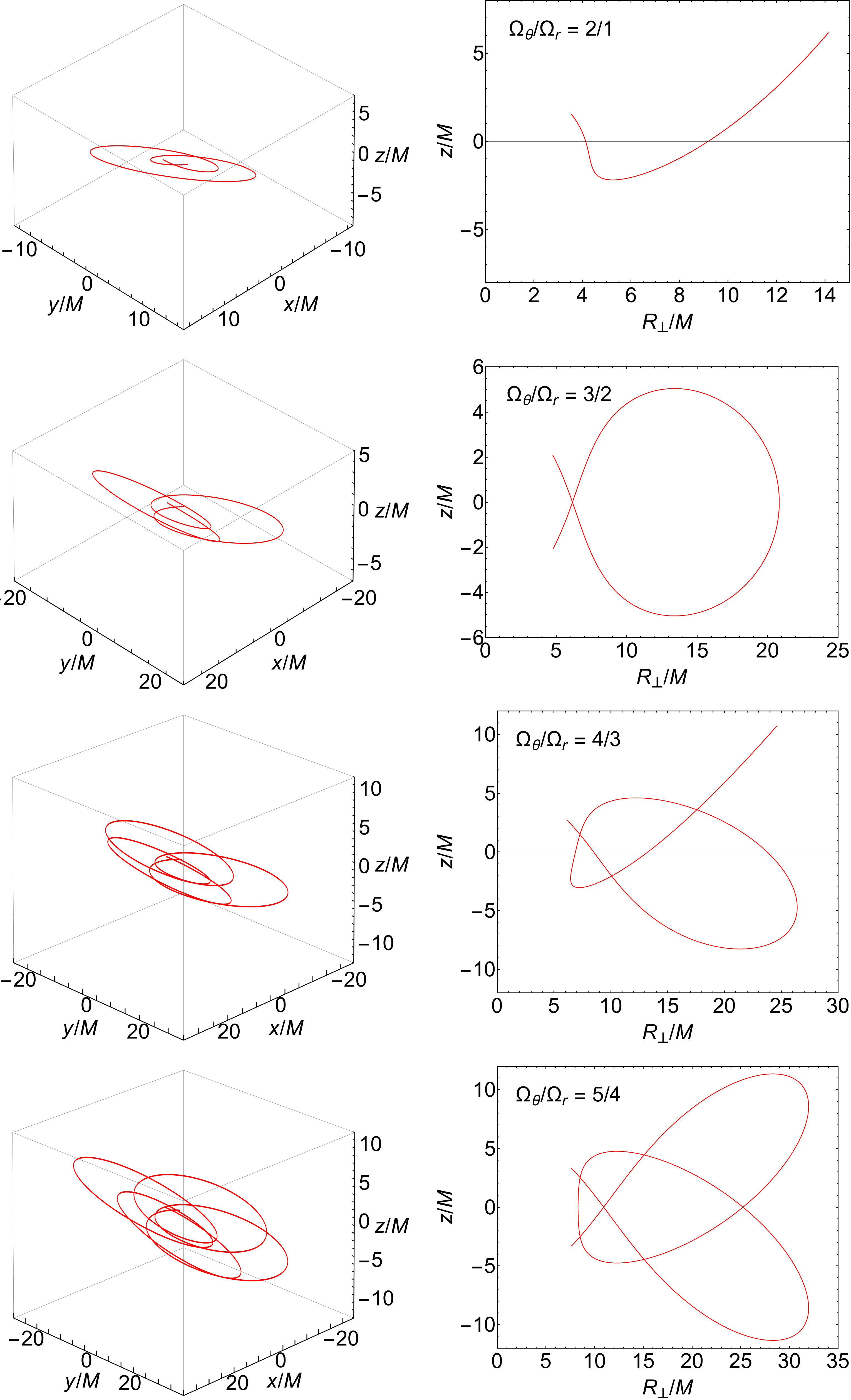}
	\caption{Meridional-plane (right column) and three-dimensional (left column) projections of inclined radial--polar resonant trajectories with frequency ratios $\Omega_\theta/\Omega_r=2{:}1$, $3{:}2$, $4{:}3$, and $5{:}4$, for $\tilde a=0.5$, $e=0.6$, $z_1=0.4$, $\alpha=0.05$, and $l_0/M=1.0$.}
	\label{plot-inclined-orbit-1}
\end{figure}

The corresponding resonant trajectories are obtained by integrating the regularized phase equations~\eqref{eq:dchirdlambda_regular} and \eqref{eq:chitheta} with an adaptive Runge--Kutta method over a full resonant period, using the constants of motion determined from the algebraic mapping. Figure~\ref{plot-equatorial-orbit} shows the closed equatorial $2{:}1$ radial--azimuthal resonant orbit for three values of $\alpha$ and three values of $l_0/M$, with $\tilde a=0.5$ and $e=0.2$. Each trajectory is a two-petal rosette that closes exactly after one radial oscillation and two azimuthal revolutions. The petals are nearly coincident for the different parameter values, with the hairy deformation producing only a slight rotation and a small radial dilation of the closed curve, which is consistent with the weak dependence of $p_{\rm res}$ found in Fig.~\ref{plot-pres}. Figure~\ref{plot-inclined-orbit-1} displays the meridional-plane projections and representative three-dimensional trajectories of the inclined radial--polar resonances $\Omega_\theta/\Omega_r=2{:}1$, $3{:}2$, $4{:}3$, and $5{:}4$ for $\tilde a=0.5$, $e=0.6$, $z_1=0.4$, $\alpha=0.05$, and $l_0/M=1.0$. The number of lobes and self-intersections in the meridional projection increases with the resonance order: the $2{:}1$ orbit is a single cusp-shaped loop, whereas the $5{:}4$ orbit develops multiple self-intersections. Although each meridional projection is closed, as required by the commensurability of $\Omega_\theta$ and $\Omega_r$, the three-dimensional trajectories are open, since the azimuthal phase does not generally return to its initial value and is not constrained by the radial--polar resonance condition.

In summary, we have developed a systematic framework for investigating bound geodesics and resonant orbital configurations in the hairy Kerr spacetime. By extracting the two radial turning points, we construct a regular radial phase equation that remains suitable for numerical integration despite the transcendental form of the radial potential. We further establish an algebraic mapping from the orbital parameters $(p,e,z_1)$ to the constants of motion $(E,\tilde L_z,\tilde Q)$, exploiting the quadratic dependence of the radial potential on the energy and angular momentum. With these constants determined, the fundamental orbital frequencies can be calculated and the locations of radial-polar and radial-azimuthal resonances can be identified.

\section{Gravitational waveforms}
\label{sec4}
\renewcommand{\theequation}{4.\arabic{equation}}
\setcounter{equation}{0}

In this section, we construct gravitational waveforms from the equatorial bound resonant orbits discussed in Sec.~\ref{sec3}. We adopt the NK approach, which combines the exact geodesic motion in the hairy Kerr spacetime with the leading-order quadrupole radiation formula in flat spacetime~\cite{Gair2005,Babak2007}. In this approximation, the Boyer--Lindquist coordinates of the particle are interpreted as spherical polar coordinates in an auxiliary flat spacetime. The resulting Cartesian trajectory is then used to calculate the gravitational radiation.

For the equatorial orbits considered here, the small object remains in the plane $\theta=\pi/2$, and its Cartesian coordinates are given by
\begin{equation}
	\label{eq:cartesian}
	x=r\cos\phi,
	\qquad
	y=r\sin\phi,
	\qquad
	z=0.
\end{equation}
Since we consider the gravitational radiation emitted over individual orbital periods, which are much shorter than the radiation-reaction timescale, the orbital evolution can be treated as conservative during the waveform calculation. We therefore employ the leading-order flat-spacetime quadrupole formula~\cite{Thorne1980, gravity-book}. The mass quadrupole moment of the orbiting particle is defined as
\begin{eqnarray}
	I_{ij}(t)
	&=&
	\int x_i'x_j'\rho(t,\bm x')\,d^3x',
	\label{eq:mass_quadrupole}
\end{eqnarray}
where
\begin{eqnarray}
	\rho(t,\bm x')
	&=&
	\mu\,\delta^{(3)}
	\left[\bm x'-\bm Z(t)\right],
	\label{eq:point_particle}
\end{eqnarray} 
is the mass density, and $\bm Z(t)$ denotes its position in the auxiliary flat spacetime. In the far-zone approximation, the metric perturbation is given by
\begin{equation}
	\label{eq:quadrupole_formula}
	h_{ij}(t)
	=
	\frac{2}{D_\text{L}} \frac{d^2 I_{ij}}{dt^2}.
\end{equation}
where $D_\text{L}$ is the luminosity distance. 
To obtain the observable gravitational-wave polarizations, we project $h_{ij}$ onto a basis transverse to the propagation direction. The unit vector pointing from the source toward the observer is
\begin{equation}
	\bm N=
	(\sin\iota\sin\zeta,\,
	\sin\iota \cos\zeta,\,
	\cos\iota),
\end{equation}
where $\iota$ and $\zeta$ specify the observer's line of sight. We introduce two orthonormal basis vectors perpendicular to $\bm N$,
\begin{eqnarray}
	\bm e_X
	&=&
	(\cos\zeta,\,-\sin\zeta,\,0),
	\label{eq:polarization_basis_1} \\
	\bm e_Y
	&=&
	(\cos\iota\sin\zeta,\,
	\cos\iota\cos\zeta,\,
	-\sin\iota).
	\label{eq:polarization_basis_2}
\end{eqnarray}
The projections of the metric perturbation onto this basis are~\cite{Babak2007}
\begin{equation}
	h_{\zeta \zeta}
	=
	h_{xx}\cos^2 \zeta 
	-h_{xy}\sin 2\zeta
	+h_{yy}\sin^2\zeta,
	\label{eq:h_phiphi}
\end{equation}
\begin{eqnarray}
	h_{\iota \iota}
	&=&
	\cos^2\iota
	\left(
	h_{xx}\sin^2\zeta
	+h_{xy}\sin 2\zeta
	+h_{yy}\cos^2\zeta
	\right)
	+ h_{zz} \sin^2\iota
	-\sin 2\iota
	\left(
	h_{xz}\sin\zeta+h_{yz}\cos\iota
	\right),
	\label{eq:h_thetatheta}
\end{eqnarray}
and
\begin{eqnarray}
	h_{\iota \zeta}
	&=&
	\cos\iota
	\left(
	\frac{1}{2}h_{xx}\sin 2\zeta
	+h_{xy}\cos 2\zeta
	-\frac{1}{2}h_{yy}\sin 2\zeta
	\right)
	+\sin\iota
	\left(
	h_{yz}\sin\zeta-h_{xz}\cos\zeta
	\right).
	\label{eq:h_thetaphi}
\end{eqnarray}
The two independent gravitational-wave polarizations are then obtained as
\begin{eqnarray}
	h_+
	&=&
	\frac{1}{2}
	\left(
	h_{\zeta\zeta}-h_{\iota\iota}
	\right),
		\label{eq:wave_polarizations_1} \\
	h_\times
	&=&
	h_{\iota \zeta}.
	\label{eq:wave_polarizations_2}
\end{eqnarray}

For the equatorial trajectories considered in this work, the particle moves entirely in the $z=0$ plane. Consequently, the mass quadrupole components involving the vertical direction vanish, namely $I_{xz}=I_{yz}=I_{zz}=0$. Their second time derivatives also vanish, yielding $h_{xz}=h_{yz}=h_{zz}=0$. The above expressions therefore simplify accordingly for equatorial motion.

The numerical waveform calculation proceeds as follows. We first integrate the geodesic equations to obtain the orbital trajectory $r(t)$ and $\phi(t)$. Substituting these quantities into Eq.~\eqref{eq:cartesian}, we construct the Cartesian trajectory $\bm Z=(x,y,0)$ and evaluate the mass quadrupole moment. For a point particle, Eq.~\eqref{eq:mass_quadrupole} reduces to
\begin{equation}
	I_{ij}(t)=\mu Z_i(t)Z_j(t).
\end{equation}
We then calculate its second time derivative numerically using finite differences along the trajectory. The resulting metric perturbation is projected onto the polarization basis~\eqref{eq:polarization_basis_1} and~\eqref{eq:polarization_basis_2}, giving the two waveform components $h_+$ and $h_\times$ through Eqs.~\eqref{eq:wave_polarizations_1} and~\eqref{eq:wave_polarizations_2}. To obtain physically normalized waveforms, we adopt the following representative source parameters:
\begin{equation}
	M=10^6\,M_\odot,\qquad
	\mu=10\,M_\odot,\qquad
	D_L=200\,{\rm Mpc},\qquad
	\iota=\zeta=\frac{\pi}{4}.
	\label{eq:waveform_parameters}
\end{equation}
These parameters determine the physical timescale and the overall amplitude of the waveform. In particular, the characteristic gravitational timescale of the central black hole is $GM/c^3\simeq 4.93\,{\rm s}$. The corresponding orbital frequencies for the representative orbits lie in the millihertz regime, while the characteristic strain amplitude is of order $10^{-21}$. These features place the signals in the frequency range targeted by space-based gravitational-wave detectors.

\begin{figure}[!t]
	\centering
	\includegraphics[width=0.8\linewidth]{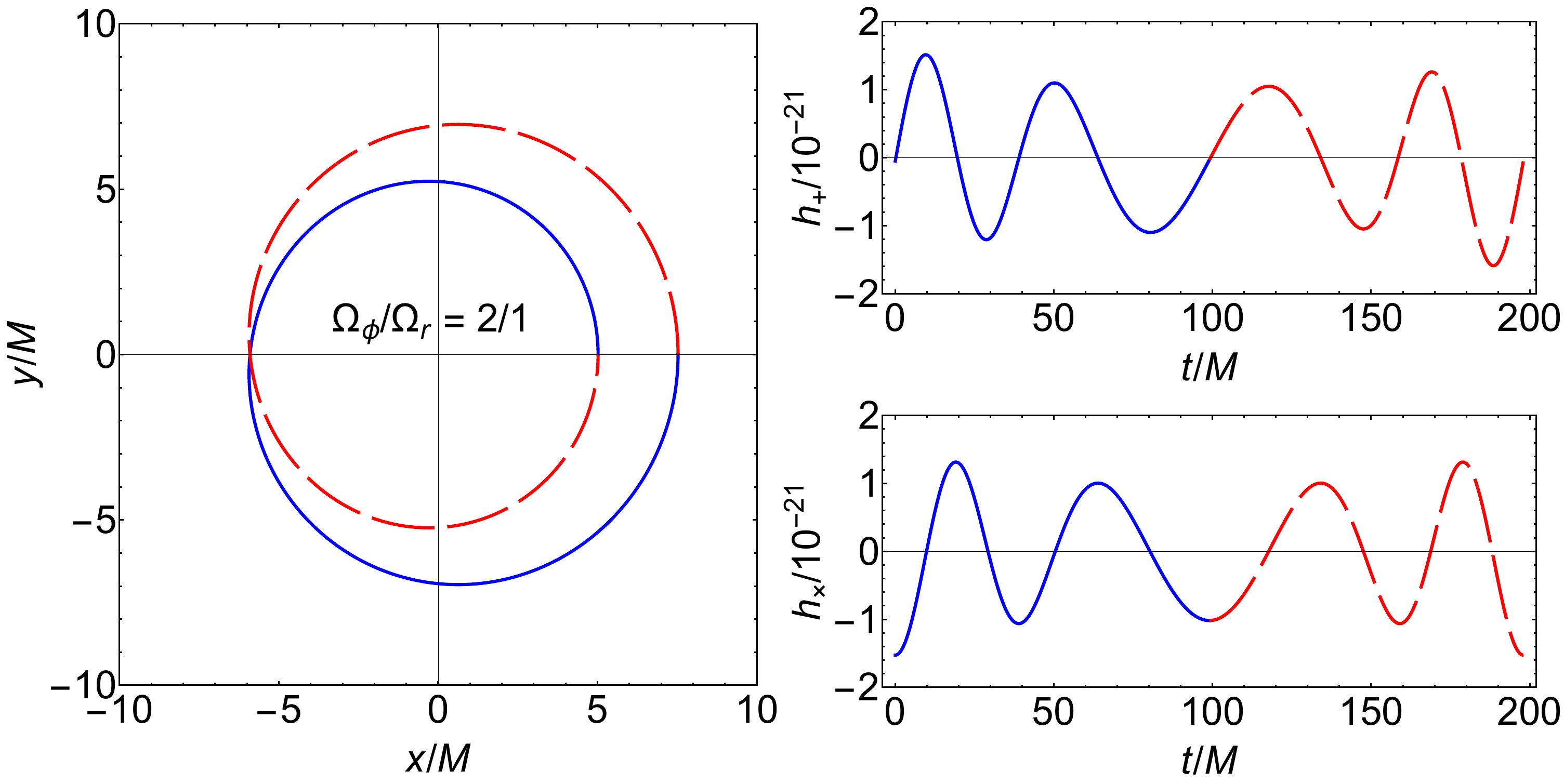}
	\caption{Equatorial periodic trajectory (left) and the corresponding quadrupole waveforms $h_+$ and $h_\times$ (right) for the radial--azimuthal resonance $\Omega_\phi/\Omega_r=2{:}1$, shown over one resonant period, with $\tilde a=0.5$, $e=0.2$, $\alpha=0.05$, $l_0/M=1.0$, and source parameters $M=10^6\,M_\odot$, $\mu=10\,M_\odot$, $D_L=200\,{\rm Mpc}$, $\iota=\zeta=\pi/4$.}
	\label{plot-orbit-waveform-m2n1}
\end{figure}

\begin{figure}[!t]
	\centering
	\includegraphics[width=0.8\linewidth]{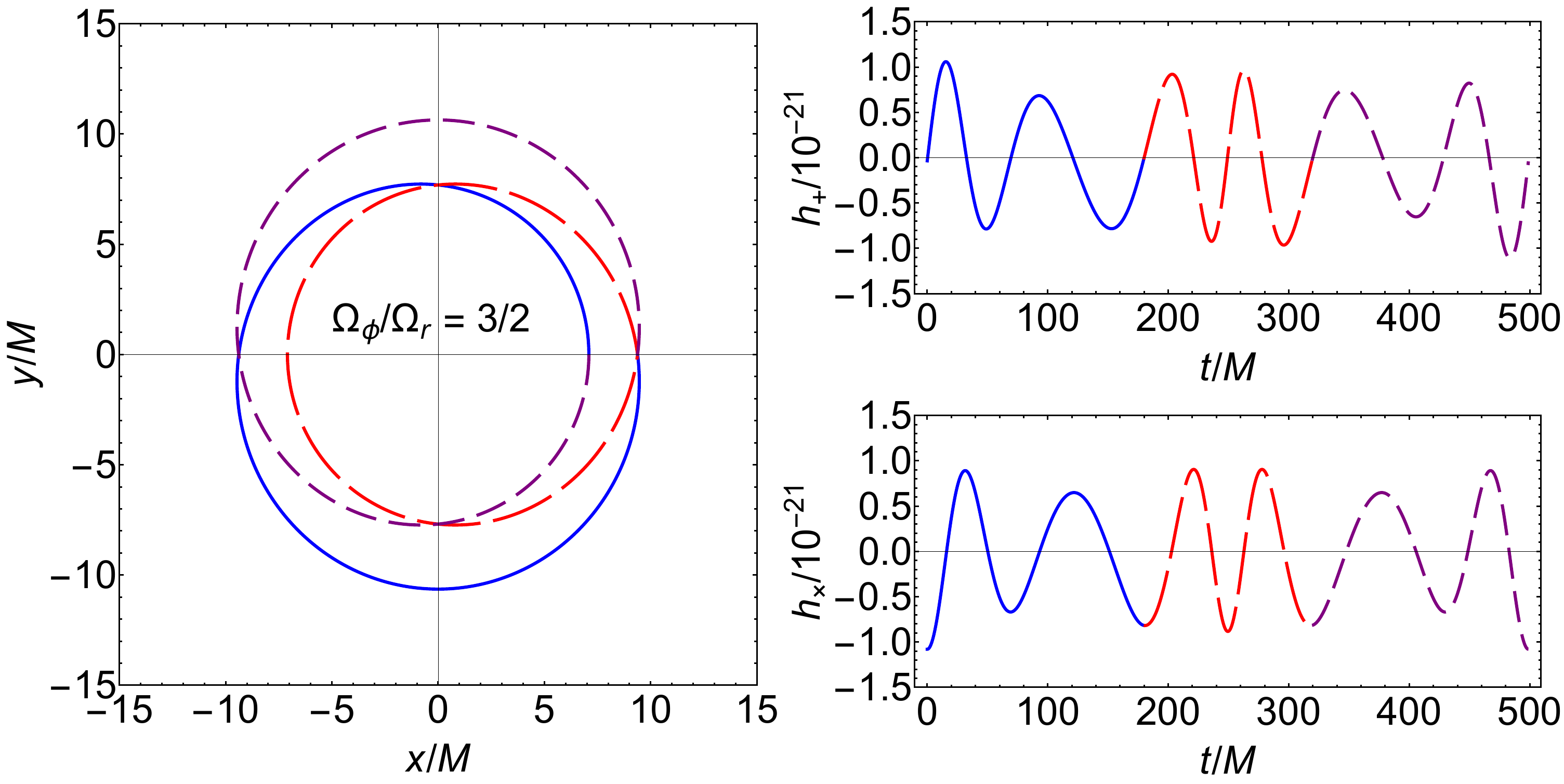}
	\caption{Equatorial periodic trajectory (left) and the corresponding quadrupole waveforms $h_+$ and $h_\times$ (right) for the radial--azimuthal resonance $\Omega_\phi/\Omega_r=3{:}2$, shown over one resonant period, with $\tilde a=0.5$, $e=0.2$, $\alpha=0.05$, $l_0/M=1.0$, and source parameters $M=10^6\,M_\odot$, $\mu=10\,M_\odot$, $D_L=200\,{\rm Mpc}$, $\iota=\zeta=\pi/4$.}
	\label{plot-orbit-waveform-m3n2}
\end{figure}

\begin{figure}[!t]
	\centering
	\includegraphics[width=0.8\linewidth]{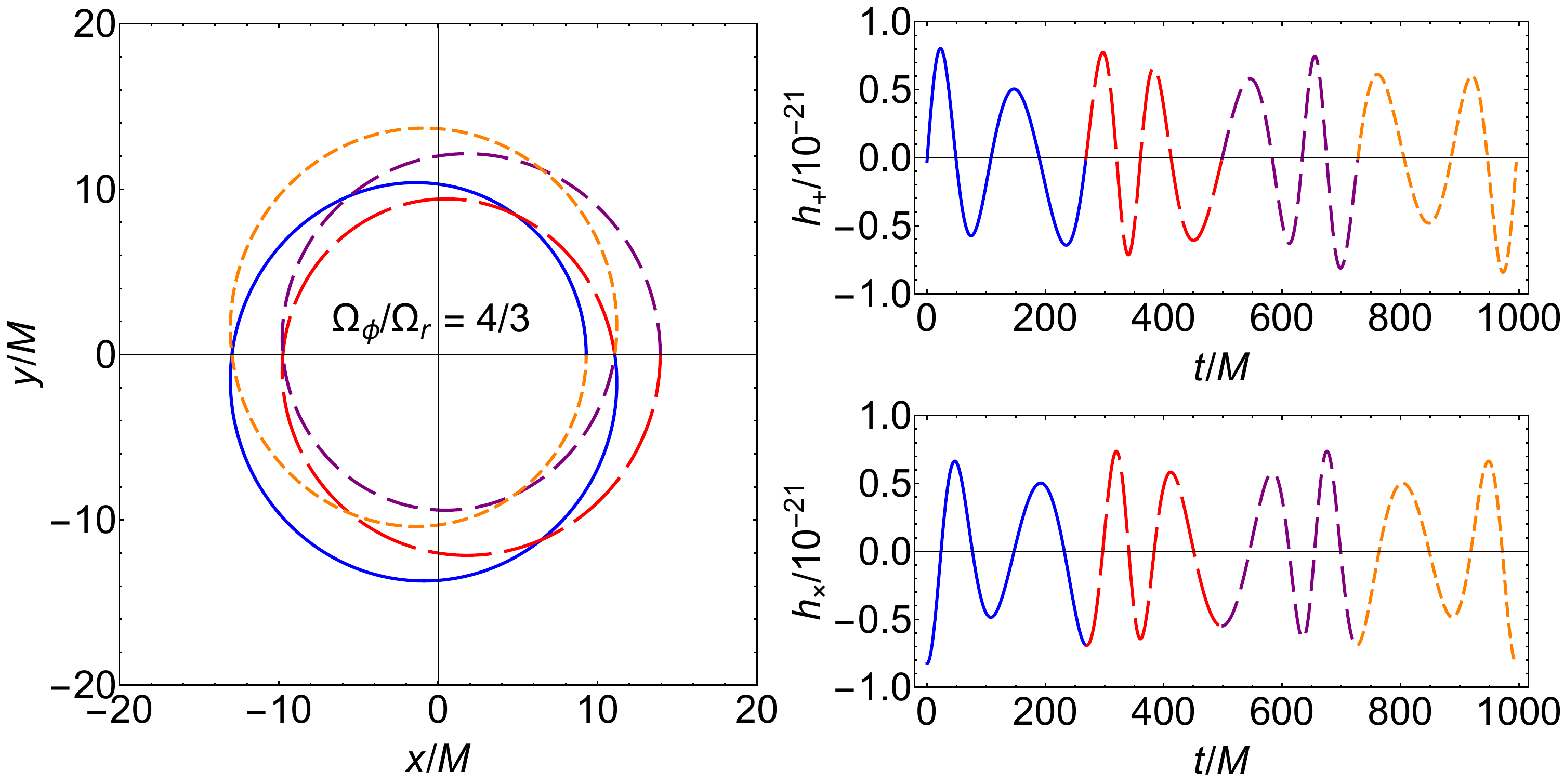}
	\caption{Equatorial periodic trajectory (left) and the corresponding quadrupole waveforms $h_+$ and $h_\times$ (right) for the radial--azimuthal resonance $\Omega_\phi/\Omega_r=4{:}3$, shown over one resonant period, with $\tilde a=0.5$, $e=0.2$, $\alpha=0.05$, $l_0/M=1.0$, and source parameters $M=10^6\,M_\odot$, $\mu=10\,M_\odot$, $D_L=200\,{\rm Mpc}$, $\iota=\zeta=\pi/4$.}
	\label{plot-orbit-waveform-m4n3}
\end{figure}

\begin{figure}[!t]
	\centering
	\includegraphics[width=0.8\linewidth]{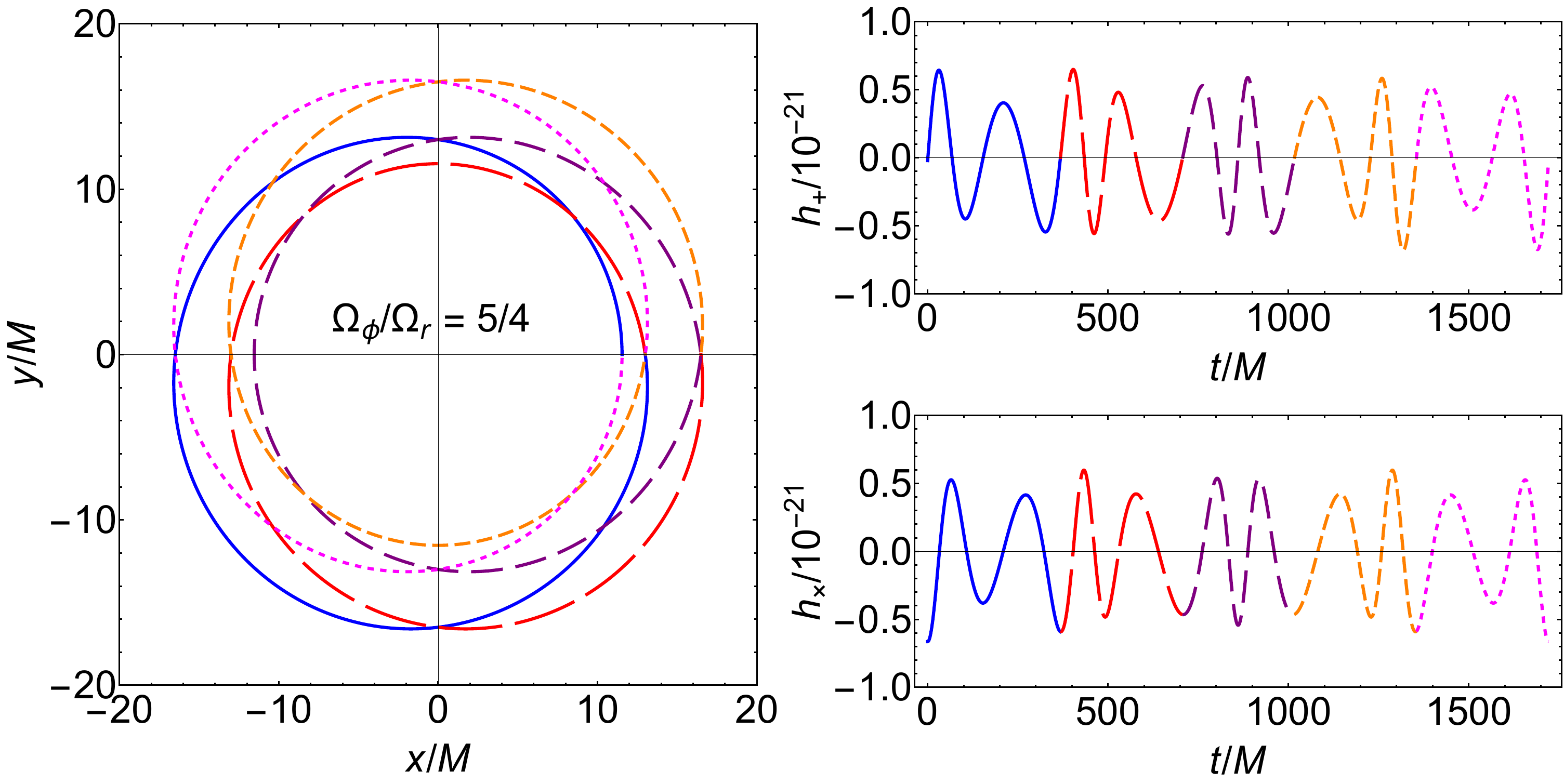}
	\caption{Equatorial periodic trajectory (left) and the corresponding quadrupole waveforms $h_+$ and $h_\times$ (right) for the radial--azimuthal resonance $\Omega_\phi/\Omega_r=5{:}4$, shown over one resonant period, with $\tilde a=0.5$, $e=0.2$, $\alpha=0.05$, $l_0/M=1.0$, and source parameters $M=10^6\,M_\odot$, $\mu=10\,M_\odot$, $D_L=200\,{\rm Mpc}$, $\iota=\zeta=\pi/4$.}
	\label{plot-orbit-waveform-m5n4}
\end{figure}

Figures~\ref{plot-orbit-waveform-m2n1}--\ref{plot-orbit-waveform-m5n4} display the equatorial periodic trajectories and their corresponding quadrupole waveforms for the radial--azimuthal resonances $\Omega_\phi/\Omega_r=2{:}1$, $3{:}2$, $4{:}3$, and $5{:}4$, respectively, with the spin and hair parameters fixed at $\tilde a=0.5$, $\alpha=0.05$, and $l_0/M=1.0$. In each figure, the left panel shows the closed orbit, and the right panels show the two polarization amplitudes $h_+$ and $h_\times$ as functions of the retarded time over one full resonant period $T_{m:n}$. As the resonance order increases, the resonant period grows, so the time window lengthens from $t/M\simeq200$ for $2{:}1$ to $t/M\simeq1700$ for $5{:}4$, and the number of wave cycles increases correspondingly. Each waveform consists of $m$ azimuthal cycles, and the radial motion imprints an amplitude and phase modulation on the dominant quadrupole oscillation; this modulation becomes more intricate as the resonance order increases, reflecting the richer structure of the higher-order closed orbits. These differences illustrate how the resonant orbital dynamics are encoded in the gravitational-wave signals.

\begin{figure}[!t]
	\centering
	\includegraphics[width=0.8\linewidth]{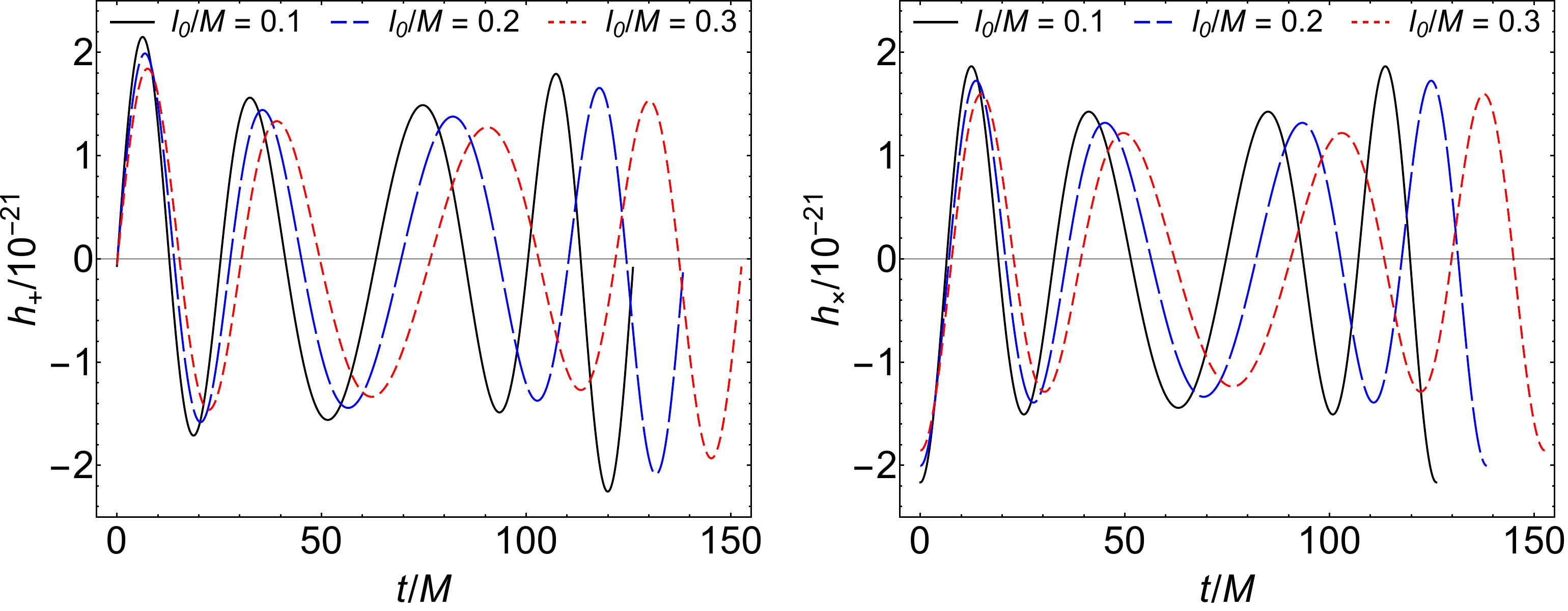}
	\includegraphics[width=0.8\linewidth]{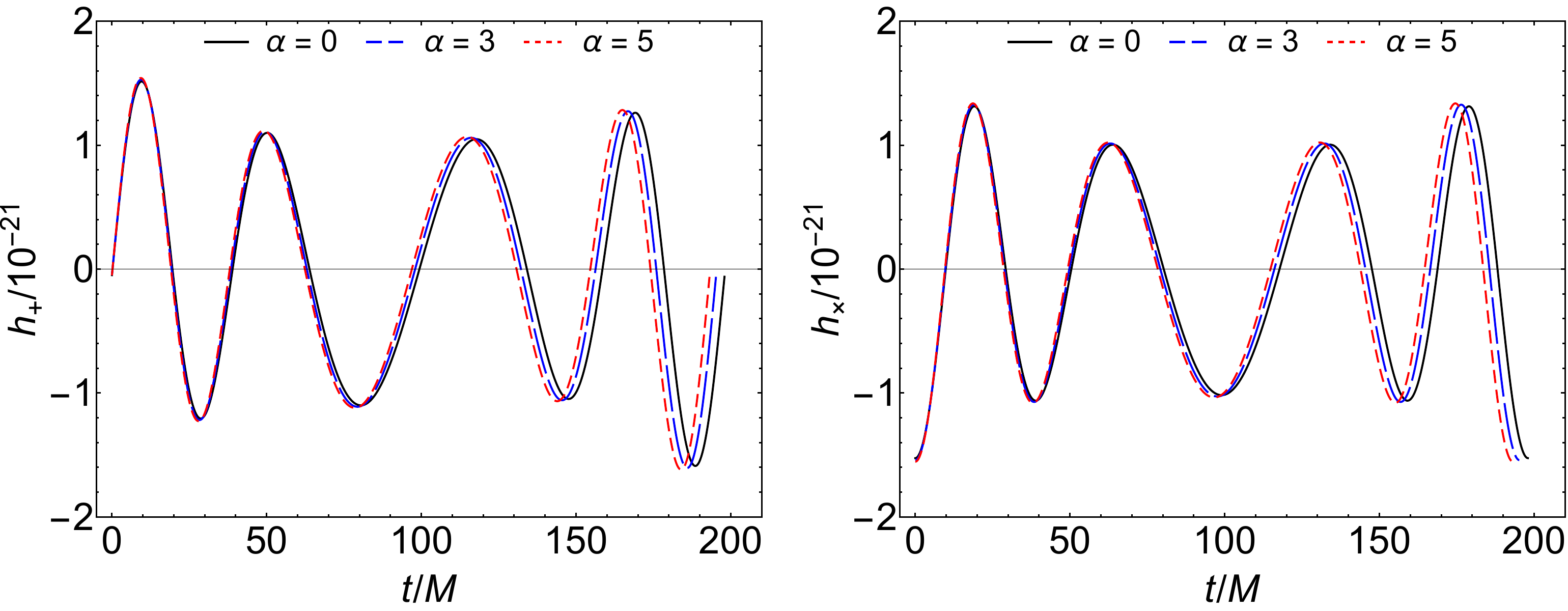}
	\caption{Quadrupole waveforms $h_+$ (left column) and $h_\times$ (right column) for the $2{:}1$ equatorial resonance with $\tilde a=0.5$ and $e=0.2$. The upper row fixes $\alpha=1.0$ and varies $l_0/M=0.1,\,0.2,\,0.3$, whereas the lower row fixes $l_0/M=1.0$ and varies $\alpha=0,\,3,\,5$. The source parameters are $M=10^6\,M_\odot$, $\mu=10\,M_\odot$, $D_L=200\,{\rm Mpc}$, and $\iota=\zeta=\pi/4$.}
	\label{plot-waveform-deformation}
\end{figure}

We next investigate the influence of the hairy parameters on the gravitational-wave signals. Figure~\ref{plot-waveform-deformation} compares the $h_+$ and $h_\times$ waveforms of the $2{:}1$ equatorial resonance for different values of $l_0/M$ and $\alpha$, with the spin fixed at $\tilde a=0.5$. The upper row shows the waveforms for $l_0/M=0.1$, $0.2$, and $0.3$ at fixed $\alpha=1.0$, while the lower row shows the results for $\alpha=0$, $3$, and $5$ at fixed $l_0/M=1.0$. Both parameters modify the radial potential $\Delta(r)$ and consequently alter the orbital frequencies and the resonant period $T_{m:n}$. In the upper row, increasing $l_0/M$ lengthens the orbital period, so the waveforms progressively dephase and accumulate a visible phase lag by the end of the window, while the amplitude envelope remains nearly unchanged. In the lower row, the $\alpha=0$, $3$, and $5$ curves almost coincide and deviate only slightly in phase and amplitude toward the end of the window. This separation of phase from amplitude is a direct consequence of the hairy deformation acting primarily through the radial dynamics, which shifts the orbital frequency without strongly changing the quadrupole geometry. The comparison demonstrates that the hairy deformation leaves distinguishable imprints on the gravitational radiation, providing a potential means of probing deviations from the Kerr spacetime through resonant EMRI signals.

\section{Conclusions and Discussion}
\label{sec5}

In this work, we have investigated generic bound timelike geodesics, their resonant periodic configurations, and the associated gravitational-wave waveforms in the spacetime of a rotating hairy Kerr black hole. The geometry is characterized by the mass $M$, spin $a$, and two hair parameters: the dimensionless hair parameter $\alpha$ and the primary-hair length scale $l_0$. It reduces to the Kerr spacetime in the limit $\alpha=0$~\cite{Contreras2021}. An important property of this geometry is that the hair modifies only the radial horizon function $\Delta(r)$, while the Hamilton--Jacobi equation remains separable and the functional form of the polar potential is preserved. Exploiting this property, we established an algebraic mapping between the orbital elements $(p,e,z_1)$ and the constants of motion $(E,L_z,Q)$. This framework allowed us to characterize the resonant structure of generic eccentric and inclined bound orbits, determine the locations of radial--polar and radial--azimuthal resonances relative to the separatrix, and construct numerical-kludge (NK) waveforms for representative equatorial resonant orbits. A key methodological result is that the mapping between orbital elements and constants of motion remains algebraic despite the transcendental nature of the radial potential $R(r)$, which arises from the exponential dependence of $\Delta(r)$. Instead of relying on the polynomial factorization available in the Kerr spacetime, we employ the turning-point decomposition. This reduces the mapping problem to an algebraic system involving the four coefficient functions $\tilde f$, $\tilde g$, $\tilde h$, and $\tilde d$. The resulting formulation provides an efficient way to determine the constants of motion from the orbital turning points and facilitates the systematic investigation of bound geodesics in this separable non-Kerr geometry.

Our results reveal that the two hair parameters affect the orbital properties in distinct ways. Figure~\ref{plot-ISCO} shows that the ISCO radius decreases monotonically with increasing $\alpha$. In contrast, at fixed $\alpha$, increasing $l_0/M$ shifts the ISCO radius toward its Kerr value. The resonant semi-latus rectum is also affected by the hairy deformation, although its dependence on the hair parameters is considerably weaker than that of the ISCO radius. For the resonances considered, $p_{\rm res}$ increases with the resonance order, but varies only slightly with the hair parameters, as can be seen in Fig.~\ref{plot-pres}. These results suggest that, within the explored parameter range, the ISCO provides a more sensitive probe of the hairy deformation than the locations of the orbital resonances. The hairy deformation also affects the morphology of the closed resonant trajectories. For the equatorial $2{:}1$ resonance, the orbit retains its characteristic two-petal rosette structure, while the orientation and extent of the petals change slightly with the hair parameters. The inclined resonant orbits exhibit increasingly complex configurations, with more lobes and self-intersections at higher resonance orders. Representative equatorial and inclined trajectories are presented in Figs.~\ref{plot-equatorial-orbit} and \ref{plot-inclined-orbit-1}, respectively. Higher-order equatorial resonances also display more pronounced zoom--whirl behavior, characterized by multiple azimuthal revolutions near periapsis within a single radial cycle. This behavior is a generic feature of strong-field orbital dynamics and should not be interpreted as a distinctive signature of the hairy deformation. The changes in orbital dynamics are accompanied by modifications in the gravitational-wave waveforms. For the representative source configuration considered in this work, these modifications are primarily reflected in the waveform phase evolution and amplitude modulation.  Moreover, the waveforms associated with the $2{:}1$, $3{:}2$, $4{:}3$, and $5{:}4$ resonances exhibit distinct temporal structures, as shown in Figs.~\ref{plot-orbit-waveform-m2n1}--\ref{plot-orbit-waveform-m5n4}. These differences reflect the dependence of the waveform morphology on the underlying orbital configurations and resonance ratios. As illustrated by the waveform comparisons in Fig.~\ref{plot-waveform-deformation}, increasing $l_0/M$ lengthens the resonant orbital period and produces a progressively larger phase difference in the $2{:}1$ waveform. By comparison, increasing $\alpha$ leads to relatively small changes in both the phase and amplitude. Thus, within the parameter range investigated, the hairy deformation leaves a more pronounced imprint on the waveform phase than on its amplitude.

The physical origin of the above results can be traced to the radial modification of the spacetime geometry. Since the hair enters the geodesic equations through $\Delta(r)$, its direct influence on the separated geodesic dynamics is confined to the radial sector, while the functional form of the polar potential $\Theta(\theta)$ remains unchanged. The resulting changes in the radial potential modify the turning points and fundamental orbital frequencies, thereby affecting the resonance conditions and the shapes of the corresponding closed trajectories. Although the polar potential retains its Kerr form, the polar motion need not coincide with that of a Kerr orbit having the same orbital elements, since the constants of motion are also modified by the hairy deformation. The changes in the orbital trajectory are subsequently encoded in the NK waveforms through the quadrupole prescription. In particular, changes in the orbital frequencies contribute to the accumulated phase differences, while modifications of the trajectory affect the temporal amplitude modulation. Meanwhile, the zoom--whirl behavior at higher resonance orders is a generic feature of strong-field geodesic motion rather than a specific consequence of the hair~\cite{LevinPerezGiz2008,Healy:2009}. Thus, the distinctive role of the hairy parameters is to modify the locations and detailed configurations of resonant orbits within an otherwise integrable dynamical framework. Our results illustrate how exact separability can be exploited to investigate the influence of deviations from the Kerr geometry on strong-field orbital dynamics and gravitational-wave emission. The algebraic mapping developed here also provides a practical advantage over nonseparable deformations, for which the corresponding orbital dynamics generally require a fully numerical treatment~\cite{Destounis:2023}. These features make the rotating hairy Kerr spacetime a useful framework for exploring strong-field tests of the Kerr hypothesis.

Despite these findings, several limitations of the present study should be acknowledged. Our orbital analysis is based on geodesic motion and neglects gravitational self-force and radiation-reaction effects. Consequently, the resonant trajectories describe conservative orbital configurations rather than the evolving inspiral of an EMRI system. In addition, the gravitational-wave waveforms are constructed using the leading-order NK approach~\cite{Gair2005,Babak2007}, which employs the flat-space quadrupole formula~\cite{Thorne1980,Peters:1963}. Although this approach captures the main features of waveform modulation, it does not incorporate the relativistic corrections and self-force effects required for precision EMRI waveform modeling~\cite{BarackCutler2004,Chua:2017}. The waveform analysis is also restricted to a representative source configuration and equatorial radial--azimuthal resonances, without accounting for inclined resonant orbits or the time-dependent detector response~\cite{Cornish:2003}. Addressing these limitations will require incorporating gravitational self-force and radiation-reaction effects to follow EMRI inspirals through orbital resonances and investigate the accumulated phase differences between hairy and Kerr black holes~\cite{Berry2016,SperiGair2021,Flanagan:2010cd}, as well as extending the waveform calculations to inclined resonant orbits and employing more accurate waveform models.  Ultimately, these improvements will help determine whether the waveform signatures identified in this work can be distinguished from Kerr predictions and used to constrain the properties of hairy black holes.

\begin{acknowledgments}
	This work was supported by the National Key Research and Development Program of China (Grant No.\ 2023YFC2206701), the National Natural Science Foundation of China (Grants No.\ 12475056, No.\ 12247101, and No.\ 12575055), the National Natural Science Foundation of Gansu Province (Grant No.\ 22jR5RA389), and the ``111 Center'' (Grant No.\ B20063). Yu-Peng Zhang was supported by ``Talent Scientific Fund of Lanzhou University''.
\end{acknowledgments}

\end{document}